\documentclass[]{elsarticle}

\usepackage[a4paper, margin=2cm]{geometry}
\usepackage{lineno}
\usepackage[hidelinks]{hyperref}
\usepackage{amsfonts}
\usepackage{amssymb}
\usepackage{amsmath}
\usepackage{mathtools}
\usepackage{multicol}
\usepackage{amsthm}
\usepackage{algorithm}
\usepackage{algpseudocode}
\usepackage{comment}
\usepackage{placeins}
\usepackage{appendix}
\usepackage{subcaption}
\usepackage{amsmath,amsfonts,bm,bbold}

\def\Secref#1{Section~\ref{#1}}
\def\eqref#1{Equation~(\ref{#1})}
\def\twoeqref#1#2{Equations~(\ref{#1}) and~(\ref{#2})}
\def\Algref#1{Algorithm~\ref{#1}}

\def\Rmkref#1{Remark~\ref{#1}}

\def\Thmref#1{Theorem~\ref{#1}}
\def\Propref#1{Proposition~\ref{#1}}

\def\alphaVec{{\bm{\alpha}}}

\def\thetaVec{{\bm{\theta}}}

\def\xVec{{\mathbf{x}}}

\def\zeroVec{{\bm{0}}}

\def\iRandVec{{\mathbf{I}}}

\def\xRandVec{{\mathbf{X}}}

\def\E{{\mathbb{E}}}
\def\V{{\mathbb{V}}}
\def\Covar{{\mathrm{Cov}}}

\def\inde{{\ \perp\!\!\!\perp \ }}
\def\fX{{f_{\mathbf{X}}}}

\def\gopt{{g_{\text{opt}}}}

\def\gopti{{g_{\text{opt}}^{(i)}}}
\def\goptu{{g_{\text{opt}}^{(u)}}}

\newcommand{\Dkl}{\mathrm{D}_{\mathrm{KL}}}

\DeclareMathOperator*{\argmax}{arg\,max \ }
\DeclareMathOperator*{\argmin}{arg\,min \ }

\newcommand{\abs}[1]{\left| #1 \right|}

\def\R{{\mathbb{R}}}

\def\dMultiSet{{\mathcal{P}\left(d\right)}}
\def\dMultiSetBar{{\overline{\mathcal{P}}\left(d\right)}}

\def\emptySet{{\varnothing}}

\def\intlbracket{{[\![}}
\def\intrbracket{{]\!]}}

\def\etauPF{{\widehat{\eta}_{u}^{\text{PF}}}}
\def\etaukNN{{\widehat{\eta}_{u}^{\text{kNN}}}}
\def\etaiISCV{{\widehat{\eta}_{i,\text{ISCV}}^{\mathrm{rank}}}}
\def\etauISCVkNN{{\widehat{\eta}_{u,\text{ISCV}}^{\mathrm{kNN}}}}

\def\voisins#1{{\kappa_{#1}}}
\def\VEu{{\text{VE}_u}}
\def\VEi{{\text{VE}_i}}
\def\Sob{{\text{S}}}
\def\Shap{{\text{Sh}}}

\def\Nmax{{N_{\text{max}}}}

\def\openturns{\mbox{OpenTURNS}\xspace}
\usepackage{xcolor}

\usepackage{tikz}
\usetikzlibrary{shapes.misc}
\usepackage{standalone}
\usetikzlibrary{positioning}
\usetikzlibrary{shapes.geometric}
\usetikzlibrary{patterns}
\usetikzlibrary{patterns.meta}
\usetikzlibrary{intersections}

\usepackage{xspace}
\usepackage{booktabs}
\modulolinenumbers[5]

\begin{document}

\newcommand{\theoremName}{Theorem}
\newcommand{\corollaryName}{Corollary}
\newcommand{\propositionName}{Proposition}
\newcommand{\lemmaName}{Lemma}
\newcommand{\propertyName}{Property}
\newcommand{\definitionName}{Definition}
\newcommand{\axiomName}{Axiom}
\newcommand{\remarkName}{Remark}
\newcommand{\exampleName}{Example}

\newtheorem{theorem}{\theoremName}[section]
\newtheorem{corollary}[theorem]{\corollaryName}
\newtheorem{proposition}[theorem]{\propositionName}
\newtheorem{lemma}[theorem]{\lemmaName}

%% Other environments with independent numbering
\newtheorem{property}{\propertyName}[section]
\newtheorem{definition}{\definitionName}[section]
\newtheorem{axiom}{\axiomName}[section]
\newtheorem{remark}{\remarkName}[section]
\newtheorem{example}{\exampleName}[section]

\newcommand{\hb}[1]{\textcolor{brown}{#1}}
\newenvironment{bh}{\color{brown}}{}

\newenvironment{jdc}{\color{purple}}{}

\renewcommand{\topfraction}{0.9}        % part max. de la page pour les flottants en haut
\renewcommand{\bottomfraction}{0.8}     % idem en bas
\renewcommand{\textfraction}{0.07}      % part min. de texte sur une page
\renewcommand{\floatpagefraction}{0.8}  % remplissage min. d'une page de flottants
\setcounter{topnumber}{4}
\setcounter{totalnumber}{6}

\begin{frontmatter}

   \title{Variance-reduced estimation of global sensitivity indices from a common input-output sample using importance sampling and control variates}


    \author[1,2]{Julien \textsc{Demange-Chryst}\corref{mycorrespondingauthor}}
    \cortext[mycorrespondingauthor]{Corresponding author}
    \ead{julien.demange-chryst@onera.fr}

    \author[1,2]{Haythem \textsc{Boucharif}}
    \ead{haythem.boucharif@onera.fr}

    \address[1]{ONERA/DTIS, Université de Toulouse, F-31055 Toulouse, France}
    \address[2]{Fédération ENAC ISAE-SUPAERO ONERA, Université de Toulouse, Toulouse, France}

\begin{abstract}
We investigate the joint use of importance sampling and control variates to estimate variance-based global sensitivity indices using a common input-output sample. The proposed framework combines a single importance sampling distribution with separate control variates for each sensitivity index, allowing model evaluations to be shared across multiple sensitivity indices without requiring samples from conditional input distributions. For non-negative model outputs, we establish that suitable oracle control variates yield simultaneous zero-variance estimators, independently of the chosen admissible sampling distribution. Building on this theoretical result, we develop practical rank-based and nearest-neighbour estimators, in which the sampling distribution and control variates are approximated from the same initial sample. Numerical experiments show that the approach substantially reduces the variability of first-order Sobol indices and Shapley effects under a fixed computational budget. For total-order Sobol indices, the nearest-neighbour approximation induces a bias that offsets the variance reduction, which delimits the current scope of the method.

\end{abstract}

\begin{keyword}
    Sensitivity Analysis \sep Sobol indices \sep Shapley effects \sep Variance reduction \sep Rank approximation \sep Nearest-neighbour approximation.
\end{keyword}

\end{frontmatter}

%\linenumbers

\section{Introduction}
\label{sec:introduction}

More and more physical phenomena and complex systems are represented by black-box numerical models, which are often computationally expensive to evaluate (several hours or days of CPU time) and whose complexity makes them impossible to study analytically. For a better understanding of such models and their validation, sensitivity analysis aims at providing decision-making tools by studying the impact of the input variables on the behaviour of a quantity of interest depending on the output \cite{pianosi2016sensitivity,razavi2021future}. It can be carried out for various purposes such as fixing non-influential input variables at nominal values or identifying the most influential ones to decrease their variability \cite{saltelli2004sensitivity,iooss2017introduction}. Classically, a sensitivity analysis is performed on the model output but it can also be done on several quantities of interest derived from it \cite{fort2016new}, such as quantiles \cite{maume2018estimation} or threshold exceedance events \cite{raguet2018target} for example. To do so, several kinds of methods exist. On the one hand, local sensitivity analysis \cite{helton1993uncertainty,borgonovo2001new} aims to study the local impact of each input variable on the quantity of interest around a nominal point, such as the mean value of the input distribution for example. On the other hand, global sensitivity analysis \cite{iooss2015review} aims to evaluate the impact of the input variables and their interactions on the quantity of interest over the whole input domain. Many families of methods have been developed, including graphical analysis, derivative-based sensitivity analysis \cite{kucherenko2009monte}, moment-independent sensitivity analysis \cite{borgonovo2007new,da2015global,de2016new} or variance-based sensitivity analysis \cite{sobol1993sensitivity,owen2014sobol}.

In this article, we are interested in the estimation of variance-based sensitivity indices. When the input variables are independent, the Sobol indices \cite{sobol1993sensitivity} quantify the proportion of the output variance explained by each variable or subgroup of variables. In contrast, when the input variables are dependent, the Sobol indices lose their usual interpretation based on an orthogonal variance decomposition and alternative indices have been developed \cite{li2010global,chastaing2012generalized,mara2012variance,tarantola2017variance}. Here, we focus on the Shapley effects \cite{owen2014sobol}, indices that come from game theory \cite{shapley1953value} and which allow for an easy interpretation as a percentage of the output variance allocated to each variable. Estimation procedures for the sensitivity indices depend on the type of access available to the model. In the \emph{given-model} setting, Pick--Freeze methods estimate conditional moments through evaluations at suitably coupled inputs~\cite{sobol1993sensitivity,saltelli2002making}. In the \emph{given-data} setting, rank-based and nearest-neighbour methods reuse an existing input-output sample across indices~\cite{gamboa2022global,broto2020variance}, but the sampling distribution is fixed. Importance sampling (IS) and control variates (CV) provide complementary variance-reduction mechanisms. Their combination allows multiple expectations to be estimated from a common sample, with an application to the first-order Sobol indices based on a Pick--Freeze construction in an augmented input space~\cite{demange2023efficient}. Moreover, optimal importance sampling distributions have also been characterised for the expectations $\eta_u$~\cite{boucharif2025importance}, but their individual optimality does not directly provide a common sampling strategy for all indices.

Sobol indices and Shapley effects can be written as functions of several expectations involving conditional moments, so their estimation is a multiple-expectation problem. In this article, we exploit this structure in a \textit{common-sample} setting by combining both importance sampling and control variates. Our aim is to reduce the variance of all the estimators using a single sample drawn from a common auxiliary distribution, so that model evaluations are shared across indices, as in rank-based and nearest-neighbour approaches. We first study the oracle case. For non-negative outputs, we show that suitable control densities and coefficients associated with each index yield zero-variance estimators of the expectations $\eta_u$, simultaneously for all subsets considered and for any admissible common sampling density. Nevertheless, these optimal estimators depend on the quantities to be estimated, so they cannot be used directly, but they are the target that our practical procedure tries to approximate. The practical procedure has two stages. In a learning stage, an initial sample is used to approximate the optimal control densities within a parametric family and to build a common sampling density. In an estimation stage, a new sample is drawn from the latter, and its model evaluations are shared across all indices through rank-based and nearest-neighbour estimators. Separating the two stages ensures that the fitted control densities and the sampling density are fixed conditionally on the initial sample when computing the final estimates. The performance of this new \textit{common-sample} procedure is numerically assessed for first- and total-order Sobol indices and Shapley effects.

The remainder of this paper is organised as follows. First, \Secref{sec:is_cv} provides a review of importance sampling and control variates and \Secref{sec:reviewSA} introduces the main concepts of variance-based global sensitivity analysis. Next, \Secref{sec:sobol} presents optimal zero-variance estimators of the sensitivity indices combining importance sampling and control variates using a common sample. Then, \Secref{sec:algorithm} introduces and describes the proposed algorithm for approximating these optimal estimators and estimating sensitivity indices from a common estimation sample. In addition, \Secref{sec:numerical_experiments} illustrates the practical benefits of the proposed algorithm for estimating Sobol indices and Shapley effects through numerical test cases. Finally, \Secref{sec:conclusion} concludes the article and outlines directions for future research.

\section{Review of variance reduction methods}
\label{sec:is_cv}

First of all, let us introduce the notation that will be used in the following. We let $\xRandVec = \left(X_1,\dots,X_d\right)$ be the input random vector on the input domain $\mathbb{X} = \prod_{i=1}^d \mathbb{X}_i \subseteq \mathbb{R}^d$ with joint PDF $\fX$. Then, the measurable black-box function is defined by: \begin{equation}
    \begin{array}{l|rcl}
\phi : & \mathbb{X} & \longrightarrow & \R_+ \\
    & \xVec & \longmapsto & y = \phi\left(\xVec\right).
    \end{array} 
\end{equation} No regularity hypothesis on $\phi$ is required but the random output $Y = \phi\left(\xRandVec\right)$ is assumed to be non-negative and square integrable, i.e. $Y\in \R_+$ and $\E\left(Y^2\right) < + \infty$. 

\begin{remark}
Sobol indices and Shapley effects studied in this article are invariant under the shift $\phi \mapsto \phi - c$. A model bounded from below can therefore be made non-negative by an appropriate choice of $c$, for example $c=\inf_{\xVec\in\mathbb{X}}\phi(\xVec)$.
\end{remark}

We let $\E$ and $\V$ denote respectively the expectation and variance operators under the probability distribution $\fX$. Moreover, for any probability density $g : \mathbb{X}\longrightarrow\R_+$, we denote by $\E_g$ and $\V_g$ the corresponding operators under $g$. In addition, we let $\dMultiSet = \lbrace u \subseteq \intlbracket 1,d\intrbracket \rbrace$ denote the collection of all subsets of $\intlbracket 1,d\intrbracket$, and $\dMultiSetBar$ will refer to $\dMultiSet\backslash\{\emptySet,\intlbracket 1,d\intrbracket\}$. For any $u\in\dMultiSet$, let us write $-u = \intlbracket 1,d\intrbracket \backslash u$ for the complement of the set $u$. In particular, for all $i\in\intlbracket 1,d\intrbracket$, $-i$ refers to the set $\intlbracket 1,d\intrbracket \backslash \{i\}$. Then, for any $\xVec\in\mathbb{X}$, let $\xVec_{u} = \left(x_j\right)_{j\in u}$ be the sub-vector containing every component of $\xVec$ relative to the subset $u$ and, in particular, $\phi\left(\xVec_u,\xVec_{-u}\right)$ refers to $\phi\left(\xVec\right)$.

In this section, we recall the main principles of two standard variance reduction techniques for estimating an expectation $\eta= \E_{\fX}\left(\phi\left(\xRandVec\right)\right)$, namely importance sampling and control variates.

\subsection{Importance sampling}
\label{ss:is}

Importance sampling (IS) \cite{Kahn1951SplittingParticleTransmission} consists in rewriting the expectation $\eta$ under an auxiliary density $g : \mathbb{X} \longrightarrow \R_+$ as $\E_{g}\left(\phi\left(\xRandVec\right)w^g\left(\xRandVec\right)\right)$, where $w^g\left(\xVec\right) = \fX(\xVec)/g(\xVec)$ is the likelihood ratio, with $w^g=0$ where $g=0$. To get an unbiased estimate, we require $g>0$ almost everywhere on $\{\xVec\in\mathbb{X}:\phi(\xVec)\fX(\xVec)>0\}$. Note that in the following, we will assume that all the densities we are considering satisfy this assumption. Then, the corresponding estimator is given by: \begin{equation}\label{eq:ptisest}
\widehat{\eta}_{\mathrm{IS}}
=\frac{1}{N}\sum_{n=1}^N
\phi\left(\xRandVec^{(n)}\right)w^g\left(\xRandVec^{(n)}\right),\qquad\xRandVec^{(n)}
\overset{\mathrm{i.i.d.}}{\sim}g.
\end{equation} It is consistent and unbiased. Provided that $\eta>0$, it has zero variance if and only if $g = \gopt$ almost everywhere, with $\gopt\left(\xVec\right) = \phi\left(\xVec\right)\fX(\xVec)/\eta$ \cite{bucklew2004introduction}. This optimal density cannot be used in practice because the normalising constant is $\eta$ itself, which is the quantity to estimate. However, the optimal density $\gopt$ can be approximated by an auxiliary density, which can be non-parametric \cite{zhang1996nonparametric}, parametric \cite{de2005tutorial,rubinstein2013cross} or based on a generative model~\cite{demange2024variational}.

\subsection{Control variates}
\label{ssec:cv}

The control variates (CV) method \cite{nelson1987control} exploits known integrals of control functions to improve the estimation of an expectation. Initially introduced as an extension of Monte Carlo estimation \cite{nelson1987control,nelson1990control}, it can also be paired with IS \cite{owen1999adaptive,owen2000safe}. For conciseness, we consider a single control function, although the method easily extends to multiple controls. In the standard Monte Carlo setting, a control $h:\mathbb X\longrightarrow\R$ with known expectation gives the identity $\eta=\E[\phi(\xRandVec)-\beta h(\xRandVec)]+\beta\E[h(\xRandVec)]$, where $\beta\in\R$. To combine CV with IS, let $h$ be integrable with known integral $I_h=\int_{\mathbb X}h(\xVec)d\xVec$ and assume that $g>0$ almost everywhere on $\{\xVec\in\mathbb X:h(\xVec)\neq0\}$. Moreover, define $w_h^g(\xVec)=h(\xVec)/g(\xVec)$, with $w_h^g=0$ where $g=0$, so that $I_h=\E_g\left[w_h^g(\xRandVec)\right]$. Then, the corresponding IS--CV estimator of $\eta$ is:
\begin{equation}\label{eq:control_variates_estimator}
\widehat{\eta}_{\mathrm{ISCV}}(\beta)=\frac{1}{N}\sum_{n=1}^N\left[\phi\left(\xRandVec^{(n)}\right)w^g\left(\xRandVec^{(n)}\right)-\beta w_h^g\left(\xRandVec^{(n)}\right)\right]+\beta I_h,\qquad \xRandVec^{(n)}\overset{\mathrm{i.i.d.}}{\sim}g.
\end{equation}
When needed, we write $\widehat{\eta}_{\mathrm{ISCV}}(\beta;g,h)$ to make the dependence on the sampling density $g$ and the control function $h$ explicit.
For every fixed $\beta$, this estimator is unbiased for $\eta$. Assuming that $\phi(\xRandVec)w^g(\xRandVec)$ and $w_h^g(\xRandVec)$ are square integrable under $g$, with $\V_g(w_h^g(\xRandVec))>0$, its variance as a function of $\beta$ is minimised by:
\begin{equation}\label{eq:beta_star_cv}
\beta^\star=\frac{\mathrm{Cov}_g\left(\phi(\xRandVec)w^g(\xRandVec),w_h^g(\xRandVec)\right)}{\V_g\left(w_h^g(\xRandVec)\right)},
\end{equation}
and the resulting estimator satisfies $\V_g(\widehat{\eta}_{\mathrm{ISCV}}(\beta^\star)) \leq \V_g(\widehat{\eta}_{\mathrm{IS}})$. In practice, $\beta^\star$ can be estimated by replacing the covariance and variance in \eqref{eq:beta_star_cv} with their empirical counterparts \cite{glynn2002some}, or by solving a least-squares optimisation problem \cite{owen1999adaptive,leluc2021control}. Estimating $\beta^\star$ from the same sample used for the final estimate generally introduces a finite-sample bias, and under square-integrability and consistency of the estimated coefficient, the resulting estimator has the same first-order asymptotic distribution as its oracle counterpart~\cite[Theorem~1]{glynn2002some}.

\section{Review of sensitivity analysis}
\label{sec:reviewSA}

In this section, we recall the general principle of variance-based global sensitivity analysis and define both Sobol and Shapley indices. We also present some estimation schemes for these indices.

\subsection{Sobol indices and their estimation}
\label{ssec:sobol_est}

The foundations of variance-based global sensitivity analysis with independent input variables rely on the functional decomposition of Hoeffding \cite{hoeffding1948} and the resulting decomposition of the variance of $Y$. By identification, one can define the Sobol indices for variance-based global sensitivity analysis \cite{sobol1993sensitivity}. Assuming $\V\left(\phi(\xRandVec)\right)>0$, the first- and total-order Sobol indices are defined for all $i\in\intlbracket 1,d\intrbracket$ by: \begin{equation}\label{eq:sobol}
    \Sob_i = \dfrac{\V\left[\, \E\!\left(\phi(\xRandVec)\mid X_i\right) \right]}{\V\left(\phi(\xRandVec)\right)} \in [0,1] \quad \mbox{ and } \quad \Sob_i^T= 1-\dfrac{\V\left[\E\left(\phi\left(\xRandVec\right)|\xRandVec_{-i}\right)\right]}{\V\left(\phi(\xRandVec)\right)} \in [0,1].
\end{equation}
The index $\Sob_i$ quantifies the proportion of the output variance explained by the input $X_i$ alone, whereas the index $\Sob_i^T$ quantifies the proportion of the output variance explained by the input $X_i$, including its own contribution and all interactions involving it. In particular, we have $\Sob_i \leq \Sob_i^T$. More generally, the Sobol indices associated with all non-empty subsets in the Hoeffding decomposition are non-negative and sum up to $1$, whereas the first-order indices satisfy $\sum_{i=1}^d \Sob_i \leq 1$ and the total-order indices satisfy $\sum_{i=1}^d \Sob_i^T \geq 1$.

Estimating Sobol indices at a reasonable cost is a challenging task because they involve variances of conditional expectations in \eqref{eq:sobol}, but this problem has already been widely studied in the literature. Although there exist several families of estimation schemes (FAST/RBD \cite{saltelli1999quantitative, tarantola2006random}, surrogate-model-based methods \cite{sudret2008global,marrel2009calculations}), we will focus here on Monte Carlo-based approaches. The Pick--Freeze estimation procedure is the most common one, and it was introduced in \cite{sobol1993sensitivity, homma1996importance}. The authors showed that the numerator of the Sobol index in \eqref{eq:sobol} can be written as a covariance between two model outputs, with the interpretation of picking and freezing some input variables. More precisely, we have: \begin{equation}\label{eq:PF}
    \VEi \coloneqq \V\left[\E\left(\phi\left(\xRandVec\right)|X_i\right)\right] = \underbrace{\E\left[\E\left(\phi\left(\xRandVec\right)|X_i\right)^2\right]}_{\eqqcolon\eta_i} - \E\left(\phi\left(\xRandVec\right)\right)^2=\underbrace{\E\left(\phi\left(\xRandVec\right)\phi\left(\xRandVec^i\right)\right)}_{\eqqcolon\eta_i} - \E\left(\phi\left(\xRandVec\right)\right)^2,
\end{equation} where $\xRandVec^{i} = \left(X_i,\xRandVec_{-i}'\right)$ with $\xRandVec_{-i}' \sim \xRandVec_{-i}$ and $\xRandVec_{-i}'\inde \xRandVec$, where $\inde$ is the independence symbol. In other words, the random vectors $\xRandVec$ and $\xRandVec^i$ share the same component $X_i$, have the same distribution and are conditionally independent given $X_i$. Consequently, the corresponding estimator of $\eta_i$ is:
\begin{equation}\label{eq:PFestimator}
\widehat{\eta}_i^{\mathrm{PF}}=\dfrac{1}{N}\sum_{n=1}^N\phi\left(\xRandVec^{(n)}\right)\phi\left(X_i^{(n)},\xRandVec_{-i}^{\prime(n)}\right),\qquad \left(\xRandVec^{(n)},\xRandVec^{\prime(n)}\right)\overset{\mathrm{i.i.d.}}{\sim}\fX\otimes\fX.
\end{equation} Thus, estimating the $d$ first-order Sobol indices with this construction requires $(d+1)N$ calls to the model $\phi$. The statistical properties of Pick--Freeze estimators have been widely studied \cite{janon2014asymptotic, gamboa2016statistical}. In particular, $\widehat{\eta}_i^{\mathrm{PF}}$ is consistent and, provided that $\E\left[\phi(\xRandVec)^2\phi(\xRandVec^i)^2\right]<\infty$, asymptotically normal. It is also asymptotically efficient in the model of exchangeable output pairs considered in \cite{janon2014asymptotic}. Since \eqref{eq:PF} is still valid for any subset $u\subseteq\intlbracket 1,d\intrbracket$, similar estimators have been developed at any order, as well as for the total-order indices \cite{homma1996importance}. Alternatively, some works have considered the estimation of Sobol indices, and in particular the expectations $\eta_i$ for $i\in\intlbracket 1,d\intrbracket$, using non-parametric methods with a single $N$-sample distributed according to $\fX$, leading to the so-called \emph{given-data} setting. The rank-based approach proposed in \cite{gamboa2022global} yields estimators of the expectations $\eta_i$ given for all $i\in\intlbracket 1,d\intrbracket$ by: \begin{equation}\label{eq:sobolPFrank}
\widehat{\eta}_i^{\text{rank}}=\dfrac{1}{N-1}\sum_{n=1}^{N-1}\phi\left(\xRandVec^{(\pi_i(n))}\right)\phi\left(\xRandVec^{(\pi_i(n+1))}\right),\qquad \xRandVec^{(n)}\overset{\mathrm{i.i.d.}}{\sim}\fX,
\end{equation} where $\pi_i$ is the permutation of $\intlbracket 1,N\intrbracket$ satisfying $X_i^{(\pi_i(1))} \leq \dots \leq X_i^{(\pi_i(N))}$ (where ties are broken arbitrarily). In other words, this estimator uses only the available sample to approximate the Pick--Freeze estimator in \eqref{eq:PFestimator}. This generally introduces a finite-sample bias, but the estimator is consistent and asymptotically normal under suitable regularity conditions. Note that because of the ordering performed, this approach does not directly extend to conditioning on several input variables, as required for total-order Sobol indices when $d>2$. Extensions using higher lags \cite{klein2024efficient} and kernel-based estimators \cite{da2026sensitivity} have recently been introduced.

Other works investigated the use of importance sampling and/or control variates to estimate Sobol indices. The authors of \cite{beaurepaire2014computation} proposed a single-loop Monte Carlo estimator based on a reweighting scheme involving auxiliary correlated variables and an extrapolation procedure to recover the Sobol indices. Similarly, \cite{borgonovo2024total} proposed reweighting approaches for estimating total effects with dependent or constrained inputs. However, these methods do not explicitly address the selection of an auxiliary sampling density that minimises estimator variance. Moreover, the authors of \cite{kucherenko2015} applied control variates to the classical Pick--Freeze estimator of total-order Sobol indices. Closer to the present article, the authors of \cite{demange2023efficient} combined both importance sampling and control variates in the augmented space $\mathbb{X}\times \mathbb{X}$ to estimate the $d+2$ expectations $\eta_i$ for all $i\in \intlbracket 1,d \intrbracket$ as well as $\eta = \E_\fX\left(\phi\left(\xRandVec\right)\right)$ and $\eta^{(2)} = \E_\fX(\phi\left(\xRandVec\right)^2)$. However, the proposed method cannot be directly adapted to the case where only a single $N$-sample distributed according to an auxiliary sampling distribution on $\mathbb{X}$ is available. In addition, the authors of \cite{boucharif2025importance} studied the introduction of importance sampling in the estimation procedure of the Sobol indices, in particular for asymptotically efficient estimators, in a general setting allowing $\phi$ to take both positive and negative values. They first derived a new representation of $\eta_i$ using importance sampling weights on the outputs. In particular, for non-negative $\phi$, the auxiliary sampling density that yields zero asymptotic variance for both asymptotically efficient estimators and rank-based estimators of $\eta_i$ is given by:
\begin{equation}\label{eq:g_opt_i}
\forall \xVec\in\mathbb{X},\quad 
\gopti(\xVec)=\dfrac{\phi(\xVec)\,\fX(\xVec)\,\E\left(\phi\left(\xRandVec\right)|X_i=x_i\right)}{\eta_i}.
\end{equation}
Note that an alternative proof of this result is given in Appendix B.2 of \cite{demange2024phd}. Nevertheless, these optimal densities generally depend on the index $i$. Approximating and sampling from a separate density for each index increases the computational cost with the dimension, while their individual optimality does not directly provide a common sampling strategy for estimating all Sobol indices simultaneously.

\subsection{Shapley effects and their estimation}

When the inputs are dependent, the Hoeffding decomposition is no longer unique and even if it is still possible to define and compute Sobol indices, they do not allow us to clearly identify the origin of the variability of the output anymore. To address this issue, several solutions have been proposed \cite{li2010global,chastaing2012generalized,mara2012variance,tarantola2017variance}, but here we will focus on the Shapley indices. By analogy with game theory \cite{shapley1953value}, the author of \cite{owen2014sobol} introduced new variance-based sensitivity indices, called Shapley effects, which can deal with correlated inputs and are defined for all $i\in\intlbracket 1,d\intrbracket$ by:\begin{equation}\label{eq:shapley}
    \Shap_i = \dfrac{1}{d\V\left(\phi(\xRandVec)\right)} \sum_{u\subseteq -i} \binom{d-1}{\abs{u}}^{-1} \left(\text{VE}_{u\cup\{i\}} - \text{VE}_u\right),
\end{equation} where for any subset $u\subseteq\intlbracket 1,d\intrbracket$, $\text{VE}_u=\V\left[\E\left(\phi\left(\xRandVec\right)|\xRandVec_u\right)\right]$. The Shapley effects allow an easy interpretation since they are all non-negative and sum to one. Thus, they give a quantitative measure, as a percentage, of the influence of each input on the variability of the output taking into account both interaction and dependence between input variables.

Estimating the $d$ Shapley indices is a challenging task because they depend on the $2^d$ closed Sobol indices, as shown in \eqref{eq:shapley}. The most common estimation schemes of the literature are composed of two steps \cite{song2016shapley,broto2020variance}: the estimation of conditional indices $\VEu$ for some $u\in\dMultiSetBar$, and the aggregation procedure. Since $\text{VE}_\varnothing = 0$ and $\text{VE}_{\intlbracket 1,d\intrbracket} = \V\left(\phi\left(\xRandVec\right)\right)$, we only focus on estimating the conditional indices for $u\in\dMultiSetBar$ in the following. The Pick--Freeze estimator of the conditional indices at any order has been extended to the case where the input variables are dependent. Indeed, we have \cite{kucherenko2012estimation}:
\begin{equation}\label{eq:PF_dep} \VEu \coloneqq \V\left[\E\left(\phi\left(\xRandVec\right)|\xRandVec_u\right)\right] = \underbrace{\E\left[\E\left(\phi\left(\xRandVec\right)|\xRandVec_u\right)^2\right]}_{\eqqcolon\eta_u} - \E\left(\phi\left(\xRandVec\right)\right)^2=\underbrace{\E\left(\phi\left(\xRandVec\right)\phi\left(\xRandVec^u\right)\right)}_{\eqqcolon\eta_u} - \E\left(\phi\left(\xRandVec\right)\right)^2,
\end{equation} where $\xRandVec^{u} = \left(\xRandVec_u,\xRandVec_{-u}'\right)$ with $\xRandVec_{-u}' \sim\xRandVec_{-u} | \xRandVec_u$ and $\xRandVec_{-u}'\inde\xRandVec_{-u} | \xRandVec_u$. Because of the dependence structure of the input distribution, it is not possible to rely on two $N$-samples anymore to estimate $\eta_u$. Thus, the following estimator has been introduced by \cite{broto2020variance}:\begin{equation}\label{eq:PF_est_shap}
   \etauPF = \dfrac{1}{N}\sum_{n=1}^{N}\phi(\xRandVec_u^{(n)},\xRandVec_{-u}^{(n,1)})\phi(\xRandVec_u^{(n)},\xRandVec_{-u}^{(n,2)}),
\end{equation} where $ (\xRandVec_{u}^{(n)})_{n \in \intlbracket 1,N\intrbracket}$ is an i.i.d. sample from the distribution of $\xRandVec_u$ and where for all $n \in \intlbracket 1,N\intrbracket$, $(\xRandVec_{-u}^{(n,i)})_{i \in \intlbracket 1,2\intrbracket}$ are two independent random variables from the distribution of  $\xRandVec_{-u} | \xRandVec_{u} = \xRandVec_{u}^{(n)}$. This estimator requires $2N$ calls to the function. Moreover, to reduce the computational cost of the estimation of the Shapley effects, an extension to the case where only a unique i.i.d. $N$-sample is available has been introduced. It relies on the nearest-neighbour approximation, and the idea is to approximate the exact sampling from the conditional distribution by using the available sample. Formally, for any $u\in\dMultiSetBar$ and $(l,i) \in \intlbracket 1,N\intrbracket^2$, let us write $\voisins{u}(l,i) \in \intlbracket 1,N\intrbracket$ for the index of the $i$-th nearest neighbour of the point $\xRandVec_u^{(l)}$ in the subspace $\mathbb{X}_u$ (according to the Euclidean distance) among $\left(\xRandVec_u^{(n)}\right)_{n \in \intlbracket 1,N\intrbracket}$. Moreover, $\left(\voisins{u}(l,i)\right)_{i \in \intlbracket 1,N\intrbracket}$ are defined to be two by two distinct: if several points are at equal distance from $\xRandVec_u^{(l)}$ for $l \in \intlbracket 1,N\intrbracket$, ties are broken arbitrarily. In particular, $\voisins{u}(l,1) = l$ for all $l\in\intlbracket 1,N\intrbracket$. Then, the corresponding estimator is given by \cite{broto2020variance}: \begin{equation}\label{eq:PF_KNN}
      \etaukNN = \dfrac{1}{N}\sum_{n=1}^{N}\phi\left(\xRandVec^{\left(\voisins{u}(n,1)\right)}\right)\phi\left(\xRandVec^{\left(\voisins{u}(n,2)\right)}\right),\qquad \xRandVec^{(n)}\overset{\mathrm{i.i.d.}}{\sim}\fX.
\end{equation} Under some assumptions, this estimator is consistent as $N$ goes to $+\infty$, and a convergence rate has been exhibited \cite{broto2020variance}. In particular, the latter decreases when the dimension of $\mathbb{X}_u$ increases because of the nearest-neighbour approximation and the curse of dimensionality.

To get the final estimates of the Shapley effects, the aggregation procedure consists in the use of the previous estimations of the conditional indices to deduce an estimation of the indices. There are two aggregation procedures: the subset procedure \cite{broto2020variance} consisting in applying \eqref{eq:shapley}, and the random-permutation procedure \cite{castro2009polynomial} which consists in rewriting the Shapley effect as an expectation over the set of all the permutations of $\intlbracket 1,d\intrbracket$.

To conclude, alternative estimation procedures have also been developed. One can mention methods based on random forests \cite{benard2022shaff}, Gaussian processes \cite{benoumechiara2019shapley}, polynomial chaos expansion \cite{palar2023global} or based on the Möbius inversion formula \cite{plischke2021computing}. Closer to the present article, the use of control variates \cite{goldwasser2024stabilizing} in a machine learning context as well as importance sampling \cite{demange2023shapley} in a reliability context have also been investigated, but not together.

\section{Zero-variance estimators of the conditional indices combining IS and CV}
\label{sec:sobol}

Since estimating the first-order, higher-order and total-order Sobol indices as well as the Shapley effects requires estimating $\eta_u$ for some $u\in\dMultiSetBar$, we introduce in this section a new representation of these expectations combining both importance sampling and control variates. Then, we show that a suitable choice of the control functions and the control parameters can lead to zero-variance estimators.

\subsection{IS--CV representation of $\eta_u$}

In this subsection, we introduce a new representation of the expectation $\eta_u$ for all $u\in\dMultiSetBar$ combining both importance sampling and control variates. Indeed, we have the following proposition.

\begin{proposition}\label{prop:eta_iscv}
Assume that $\E_{\fX}\left[\phi(\xRandVec)^2\right]<\infty$, and let $g,h:\mathbb X\to\R_+$ be two probability density functions such that $g>0$ almost everywhere on $\{\phi\fX+h>0\}$. Then, for every $\beta\in\R$ and $u\in\dMultiSetBar$, we have:
\begin{align}\label{eq:eta_iscv}
\eta_u&=\E_g\left[\E_g\left(W_u\left(\xRandVec\right)|\xRandVec_u\right)^2 - \beta\E_g\left(H_u\left(\xRandVec;h\right)|\xRandVec_u\right)^2\right]+\beta \\
&=\E_g\left[W_u\left(\xRandVec\right)\E_g\left(W_u\left(\xRandVec\right)|\xRandVec_u\right) - \beta H_u\left(\xRandVec;h\right)\E_g\left(H_u\left(\xRandVec;h\right)|\xRandVec_u\right)\right]+\beta \label{eq:PF_ISCV_rank}\\
&=\E_g\left[W_u\left(\xRandVec\right)W_u\left(\xRandVec^u\right) - \beta H_u\left(\xRandVec;h\right)H_u\left(\xRandVec^u;h\right)\right]+\beta, \label{eq:PF_iscv_dep}
\end{align}
where $$W_u\left(\xRandVec\right) = \phi\left(\xRandVec\right)\dfrac{\fX\left(\xRandVec\right)}{g\left(\xRandVec\right)}\sqrt{\dfrac{g_u\left(\xRandVec_u\right)}{\fX_u\left(\xRandVec_u\right)}} \mbox{ and } H_u\left(\xRandVec;h\right)=\dfrac{h\left(\xRandVec\right)}{g\left(\xRandVec\right)}\sqrt{\dfrac{g_u\left(\xRandVec_u\right)}{h_u\left(\xRandVec_u\right)}},$$
with $(\xRandVec,\xRandVec^u)$ denoting a Pick--Freeze pair constructed under $g$ and all ratios set to zero when their denominators vanish.
\end{proposition}

\begin{proof}
    See Appendix~\ref{app:eta_iscv}.
\end{proof}

In the following, a sampling density $g$ and a control density $h$ satisfying the support condition of Proposition~\ref{prop:eta_iscv} are called \emph{admissible}. In this proposition, the use of a PDF $h$ as the control function is very convenient because we know that its integral is exactly equal to $1$. In addition, by applying the result of \cite{gamboa2022global} to \eqref{eq:PF_ISCV_rank}, it is possible to define a new rank-based estimator of $\eta_i$ for all $i\in\intlbracket 1,d\intrbracket$ using both importance sampling and control variates: \begin{equation}\label{eq:eta_iscv_est}
    \etaiISCV = \dfrac{1}{N-1}\sum_{n=1}^{N-1} \left(W_i\left(\xRandVec^{(\pi_i(n))}\right)W_i\left(\xRandVec^{(\pi_i(n+1))}\right) - \beta H_i\left(\xRandVec^{(\pi_i(n))};h\right)H_i\left(\xRandVec^{(\pi_i(n+1))};h\right)\right) + \beta,
\end{equation} where $\left(\xRandVec^{(n)}\right)_{n\in\intlbracket 1,N\intrbracket}$ is an i.i.d. $N$-sample distributed according to $g$ and where $\pi_i$ is the permutation of $\intlbracket 1,N\intrbracket$ satisfying $X_i^{(\pi_i(1))} \leq \dots \leq X_i^{(\pi_i(N))}$. In the same way, by applying the methodology of \cite{broto2020variance} to \eqref{eq:PF_iscv_dep}, we can introduce a new nearest-neighbour-based estimator of $\eta_u$ for $u\in\dMultiSetBar$: \begin{equation}\label{eq:eta_iscv_est_knn}
    \etauISCVkNN = \dfrac{1}{N}\sum_{n=1}^{N} \left(W_u\left(\xRandVec^{\left(\voisins{u}(n,1)\right)}\right)W_u\left(\xRandVec^{\left(\voisins{u}(n,2)\right)}\right) - \beta H_u\left(\xRandVec^{\left(\voisins{u}(n,1)\right)};h\right)H_u\left(\xRandVec^{\left(\voisins{u}(n,2)\right)};h\right)\right) + \beta.
\end{equation}

\begin{remark}
Proposition~\ref{prop:eta_iscv} can also be used to construct other families of IS--CV estimators of $\eta_u$, including kernel-based estimators as in \cite{da2026sensitivity}. Although such estimators can achieve asymptotic efficiency under suitable conditions, they require an additional step to estimate the regression function $\E[\phi(\xRandVec)\mid\xRandVec_u]$, potentially involving leave-one-out procedures to control bias. The rank-based and nearest-neighbour estimators considered here directly exploit the available sample without explicitly estimating this regression function, resulting in a simpler implementation. For this reason, kernel-based estimators are not considered in the present paper.
\end{remark}

\subsection{Optimal control function and coefficient}
\label{ssec:optimal_iscv}

We now identify a control density function and an associated coefficient yielding zero variance. A central role is played by the oracle density introduced in \cite{boucharif2025importance}, which, for non-negative $\phi$ and $0<\eta_u<\infty$, is given by: \begin{equation}\label{eq:g_opt_u}
\forall \xVec\in\mathbb{X},\quad 
\goptu(\xVec)=\dfrac{\phi(\xVec)\,\fX(\xVec)\,\E\left(\phi\left(\xRandVec\right)|\xRandVec_u=\xVec_u\right)}{\eta_u}.
\end{equation}
Choosing an appropriate control function $h$ can be delicate. Projection and regression approaches provide a framework for identifying or approximating optimal controls~\cite{glynn2002some,leluc2021control}. As in \cite{demange2023efficient}, we seek a control function $h$ and a coefficient $\beta$ that yield zero variance for the estimators in \twoeqref{eq:eta_iscv_est}{eq:eta_iscv_est_knn}. For a fixed sampling density $g$, the following lemma identifies the best control one can build from functions of $\xRandVec$ alone, and shows which density $h$ produces it.

\begin{lemma}
\label{lem:conditional_optimal_control}
Assume that $\phi$ is non-negative, $\eta_u>0$, and $W_u(\xRandVec)W_u(\xRandVec^u)$ is square integrable under $g$. Then the following properties hold.
\begin{enumerate}
\item[(i)] The orthogonal projection of $W_u(\xRandVec)W_u(\xRandVec^u)$ onto the space of square-integrable $\sigma(\xRandVec)$-measurable random variables is:
\begin{equation}
c_u^\star(\xRandVec)\coloneqq\E_g\left[W_u(\xRandVec)W_u(\xRandVec^u)\mid\xRandVec\right]=\eta_u\,\frac{\goptu(\xRandVec)}{g(\xRandVec)}.
\end{equation}
\item[(ii)] For every admissible control density $h$, with $h/g$ square integrable under $g$:
\begin{equation}
\E_g\left[H_u(\xRandVec;h)H_u(\xRandVec^u;h)\mid\xRandVec\right]=\frac{h(\xRandVec)}{g(\xRandVec)}.
\end{equation}
\item[(iii)] For every such $h$ and every $\beta\in\R$:
\begin{equation}\label{eq:ineq_opt}
\V_g\left[W_u(\xRandVec)W_u(\xRandVec^u)-c_u^\star(\xRandVec)\right]\leq\V_g\left[W_u(\xRandVec)W_u(\xRandVec^u)-\beta\left(\frac{h(\xRandVec)}{g(\xRandVec)}-1\right)\right].
\end{equation}
\end{enumerate}
Moreover, by (i) and (ii), among all admissible densities $h$, only $h=\goptu$ makes the conditional expectation in (ii) proportional to $c_u^\star(\xRandVec)$, the proportionality factor being $1/\eta_u$.
\end{lemma}

\begin{proof}
    See Appendix~\ref{app:optimal_iscv}.
\end{proof}

The previous lemma identifies $h=\goptu$ as the density for which the conditional expectation of the product control is proportional to the optimal projection onto functions of $\xRandVec$ alone. The following theorem establishes a stronger property: the product control itself is exactly proportional to the target, without requiring any conditioning. This pointwise identity yields exact cancellation and identifies an optimal control coefficient.

\begin{theorem}\label{thm:optimal_iscv}
Assume that $\phi$ is non-negative, let $u\in\dMultiSetBar$ satisfy $0<\eta_u<\infty$, and let $g$ be an admissible sampling density. Choose versions of the weights extended by zero on the exceptional null sets, as detailed in the proof. Then:

(i) for every pair $(\xVec,\xVec')\in\mathbb X^2$, we have:
\begin{equation}\label{eq:pointwise_cancel}
W_u(\xVec)W_u(\xVec') = \eta_u\,H_u(\xVec;\goptu)H_u(\xVec';\goptu).
\end{equation}

(ii) an optimal control coefficient is given by:
\begin{equation}
    \beta_u^\star=\eta_u.
\end{equation}

As a consequence, we have:
\begin{equation}
\V_g\left[
W_u\left(\xRandVec\right)\E_g\left(W_u\left(\xRandVec\right)\mid\xRandVec_u\right)
-\beta_u^\star H_u\left(\xRandVec;\goptu\right)\E_g\left(H_u\left(\xRandVec;\goptu\right)\mid\xRandVec_u\right)
\right]=0.
\end{equation}
In other words, for any admissible sampling density $g$, the control $\goptu$ with coefficient $\beta_u^\star=\eta_u$ yields a zero-variance estimator of $\eta_u$.
\end{theorem}

\begin{proof}
    See Appendix~\ref{app:optimal_iscv2}.
\end{proof}

Theorem~\ref{thm:optimal_iscv} is the Pick--Freeze analogue of the classical zero-variance property of IS--CV with a perfect control \cite{owen2000safe,demange2023efficient}. Since $H_u(\cdot\,; \goptu) = W_u/\sqrt{\eta_u}$, the control reproduces the integrand exactly, which explains why the result holds for any admissible $g$. In addition, the pointwise cancellation in Theorem~\ref{thm:optimal_iscv} applies directly to the rank-based and nearest-neighbour estimators and extends to the sensitivity indices under the corresponding oracle choices.

\begin{corollary}\label{cor:iscv_zero_variance}
Let $g$ be a common admissible sampling density and assume that the oracle densities are well defined for all subsets considered. Using a single i.i.d. sample of size $N\geq2$ from $g$, choose $(h,\beta)=(\gopti,\eta_i)$ in \eqref{eq:eta_iscv_est} and $(h,\beta)=(\goptu,\eta_u)$ in \eqref{eq:eta_iscv_est_knn}. Then:
\begin{equation}
\V_g\left(\widehat{\eta}_{i,\mathrm{ISCV}}^{\text{rank}}\right)=0,
    \qquad
\V_g\left(\widehat{\eta}_{u,\mathrm{ISCV}}^{\text{kNN}}\right)=0,
\end{equation}
simultaneously for all $i\in\intlbracket 1,d\intrbracket$ and $u\in\dMultiSetBar$ considered.

If, in addition, $0 < \V(Y) < \infty$ and $\eta$ and $\eta^{(2)}$ are estimated by their exact oracle IS--CV estimators, then all closed Sobol estimators have zero variance. Consequently, the same zero-variance property holds for the first-order and total-order Sobol estimators, as well as for the Shapley estimators obtained by the full subset aggregation in \eqref{eq:shapley}.

\end{corollary}

\begin{proof}
    See Appendix~\ref{app:iscv_zero_variance}.
\end{proof}

Note that the result of \Thmref{thm:optimal_iscv} holds for any admissible sampling density $g$, which need not depend on the subset $u\in\dMultiSetBar$. In other words, with appropriate control functions and control parameters, it is possible to make the variance of all the estimators in \eqref{eq:eta_iscv_est} and \eqref{eq:eta_iscv_est_knn} equal to $0$ at the same time with a single sampling distribution $g$, and so with a single i.i.d. $N$-sample. Nevertheless, the corresponding optimal estimators cannot be used in practice because the control densities and coefficients involve unknown quantities, including the expectations $\eta_u$ themselves. Therefore, we describe in the following a procedure to approximate these optimal estimators.

\section{New estimators of the variance-based sensitivity indices combining IS and CV}
\label{sec:algorithm}

As explained above, the previous optimal estimators of the expectations $\eta_u$ cannot be used in practice because they depend on the quantities to be estimated. Hence, we propose in this section a practical strategy to build estimators of $\eta_u$, for $u\in\dMultiSetBar$, with the aim of approximating the optimal IS--CV estimators introduced in \Secref{sec:sobol}. The idea is to approximate the optimal control functions by tractable parametric densities and then to use a single auxiliary sampling distribution for all the quantities $\eta_u$ of interest. Following the spirit of \cite{demange2023efficient}, the proposed methodology is composed of three main steps:

\begin{enumerate}
    \item Approximate the optimal control functions $\goptu$ by parametric distributions,
    \item Build a single auxiliary sampling distribution from these approximations,
    \item Compute the final IS--CV estimates of $\eta_u$ and the associated control parameters, for instance by solving a least-squares optimisation problem as in \cite{leluc2022quadrature}.
\end{enumerate}
Steps 1 and 2 form the learning stage whereas step 3 is the estimation stage. To do so, we assume that we have at our disposal an i.i.d. $N_0$-sample $\left(\xRandVec^{(n)}\right)_{n\in\intlbracket 1,N_0\intrbracket}$ drawn according to the initial distribution $\fX$.

\subsection{Approximation of the control functions}
\label{ssec:approx_control_func}

The first step is to approximate the optimal control densities. We focus on parametric families for two main reasons. First, restricting the approximation to a finite-dimensional family helps to control the statistical complexity of estimation from a limited initial sample, particularly in moderate or high dimension. Second, suitably chosen families allow inexpensive evaluations of both joint and marginal densities, which are repeatedly required in the IS--CV weights. Non-parametric approximations remain possible but are not investigated here.

More precisely, given a parametric family of distributions $\mathcal{D}_{\Theta}=\left\lbrace g_{\thetaVec};\thetaVec\in\Theta\right\rbrace$, we approximate a target density $g^\star$ by selecting its closest representative in $\mathcal{D}_{\Theta}$ in the sense of the Kullback--Leibler divergence \cite{kullback1951information}. This is the usual cross-entropy approach and amounts to solving:
\begin{equation}
     \thetaVec^\star \in \underset{\thetaVec\in\Theta}{\argmin}\ \Dkl\left(g^\star\lVert g_{\thetaVec}\right).
\end{equation}
This problem is well understood when $g^\star$ is the optimal auxiliary distribution associated with a classical expectation, such as $\eta$ or $\eta^{(2)}$. Indeed, when the target distribution is $\gopt$, and provided that the relevant divergences and logarithmic expectations are finite, the cross-entropy optimisation problem is equivalent to the following maximisation problem \cite{de2005tutorial}:
\begin{equation}
     \thetaVec^\star \in \underset{\thetaVec\in\Theta}{\argmax}\ \E_{\fX}\left[\phi\left(\xRandVec\right)\log\left(g_{\thetaVec}\left(\xRandVec\right)\right)\right].
\end{equation}
In practice, we replace this objective by its empirical counterpart computed on the available sample.

In the case of the expectations $\eta_u$ for $u\in\dMultiSetBar$, the target density is $\goptu$ from \eqref{eq:g_opt_u}. However, because of the conditional expectation involved in its definition, applying the cross-entropy method is not immediate. The following proposition shows that the corresponding optimisation problem can be rewritten in a Pick--Freeze form.

\begin{proposition}\label{prop:Dkl_goptu}
Assume that the Kullback--Leibler divergences and logarithmic expectations below are finite. For any $u\in\dMultiSet$ such that $0 < \eta_u < \infty$, we have:
\begin{equation}\label{eq:Dkl_goptu}
    \thetaVec^\star \in \underset{\thetaVec\in\Theta}{\argmin}\ \Dkl\left(\goptu\lVert g_\thetaVec\right)
    =
    \underset{\thetaVec\in\Theta}{\argmax}\ \E_\fX\left[\log\left(g_\thetaVec\left(\xRandVec\right)\right)\phi\left(\xRandVec\right)\phi\left(\xRandVec^u\right)\right].
\end{equation}
\end{proposition}

\begin{proof}
Recall that minimising $\Dkl\left(\goptu\lVert g_\thetaVec\right)$ with respect to $\thetaVec$ is equivalent to maximising $\E_{\goptu}\left[\log\left(g_\thetaVec\left(\xRandVec\right)\right)\right]$. By definition of $\goptu$, we have:
\begin{align*}
\E_{\goptu}\left[\log\left(g_\thetaVec\left(\xRandVec\right)\right)\right]
&\propto \E_\fX\left[\phi\left(\xRandVec\right)\log\left(g_\thetaVec\left(\xRandVec\right)\right)\E_\fX\left(\phi\left(\xRandVec\right)\mid \xRandVec_u\right)\right]
&&\text{(definition of $\goptu$)}\\
&=\E_\fX\left[\E_\fX\left(\phi\left(\xRandVec\right)\log\left(g_\thetaVec\left(\xRandVec\right)\right)\mid \xRandVec_u\right)\E_\fX\left(\phi\left(\xRandVec\right)\mid \xRandVec_u\right)\right]
&&\text{(law of total expectation)}\\
&=\E_\fX\left[\E_\fX\left(\phi\left(\xRandVec\right)\log\left(g_\thetaVec\left(\xRandVec\right)\right)\mid \xRandVec_u\right)\E_\fX\left(\phi\left(\xRandVec^u\right)\mid \xRandVec_u\right)\right]
&&\left(\xRandVec\mid\xRandVec_u \overset{d}{=} \xRandVec^u\mid\xRandVec_u\right)\\
&=\E_\fX\left[\E_\fX\left(\phi\left(\xRandVec\right)\phi\left(\xRandVec^u\right)\log\left(g_\thetaVec\left(\xRandVec\right)\right)\mid \xRandVec_u\right)\right]
&&\left(\xRandVec \inde \xRandVec^u \mid \xRandVec_u\right)\\
&=\E_\fX\left[\phi\left(\xRandVec\right)\phi\left(\xRandVec^u\right)\log\left(g_\thetaVec\left(\xRandVec\right)\right)\right]
&&\text{(law of total expectation)}.
\end{align*}
Since the multiplicative constant does not depend on $\thetaVec$, the two optimisation problems have the same solutions.
\end{proof}

To estimate these parameters in practice, we take advantage of the Pick--Freeze form obtained in \eqref{eq:Dkl_goptu}. This avoids the explicit estimation of the conditional expectation involved in $\goptu$, and allows us to use the available sample directly. For first-order indices, by applying the rank-based approximation of \cite{gamboa2022global}, the parameter of the control function associated with $\eta_i$ can be estimated by:
\begin{equation}\label{eq:ce_rank}
    \widehat{\thetaVec}_{N_0}^{(i)} \in \underset{\thetaVec\in\Theta}{\argmax}\sum_{n=1}^{N_0-1} \phi\left(\xRandVec^{(\pi_i(n))}\right)\phi\left(\xRandVec^{(\pi_i(n+1))}\right)\log\left(g_\thetaVec\left(\xRandVec^{(\pi_i(n))}\right)\right),
\end{equation}
where we recall that $\pi_i$ is the permutation of $\intlbracket 1,N_0\intrbracket$ satisfying $X_i^{(\pi_i(1))} \leq \dots \leq X_i^{(\pi_i(N_0))}$. Similarly, by applying the nearest-neighbour approximation of \cite{broto2020variance} to \eqref{eq:Dkl_goptu}, the parameter of the control function associated with $\eta_u$ can be estimated by:
\begin{equation}\label{eq:ce_knn}
    \widehat{\thetaVec}_{N_0}^{(u)} \in \underset{\thetaVec\in\Theta}{\argmax}\sum_{n=1}^{N_0} \phi\left(\xRandVec^{\left(\voisins{u}(n,1)\right)}\right)\phi\left(\xRandVec^{\left(\voisins{u}(n,2)\right)}\right)\log\left(g_\thetaVec\left(\xRandVec^{\left(\voisins{u}(n,1)\right)}\right)\right).
\end{equation}
Finally, the parameters of the control functions associated with $\eta$ and $\eta^{(2)}$ can be estimated by:
\begin{equation}
    \widehat{\thetaVec}_{N_0}^{(\eta)} \in \underset{\thetaVec\in\Theta}{\argmax}\sum_{n=1}^{N_0} \phi\left(\xRandVec^{(n)}\right)\log\left(g_\thetaVec\left(\xRandVec^{(n)}\right)\right) \mbox{ and }
    \widehat{\thetaVec}_{N_0}^{(\eta^{(2)})} \in \underset{\thetaVec\in\Theta}{\argmax}\sum_{n=1}^{N_0} \phi\left(\xRandVec^{(n)}\right)^2\log\left(g_\thetaVec\left(\xRandVec^{(n)}\right)\right).
\end{equation}

\begin{remark}
First, for regular full exponential families, the cross-entropy maximisation objective is concave and differentiable with respect to the natural parameter $\thetaVec\in\Theta$ \cite{rubinstein2013cross}. Moreover, some exponential families, such as Gaussian distributions, admit analytical solutions that can be estimated using their empirical counterparts under suitable non-degeneracy conditions. Finally, when considering mixtures of parametric distributions, such as Gaussian mixtures \cite{kurtz2013cross}, the cross-entropy problem can be addressed using a weighted Expectation-Maximisation algorithm \cite{dempster1977maximum,geyer2019cross}, although convergence to a global optimum is not guaranteed.
\end{remark}

\subsection{Common auxiliary sampling distribution}

The second step is to select a common auxiliary sampling distribution for all expectations of interest. Theorem~\ref{thm:optimal_iscv} shows that the oracle controls and coefficients yield zero variance under any admissible sampling density $g$. However, as explained earlier, these control functions cannot be used in practice and are approximated by a parametric distribution as described above. To overcome this limitation, we propose here several convenient choices for the auxiliary sampling distribution.

\subsubsection{Mixture}

Motivated by some theoretical results from \cite{owen2000safe,he2014optimal}, and recalling that the control functions considered here are densities, a first strategy consists in considering a mixture composed of all the control functions as the unique sampling distribution. Indeed, given $K\geq 1$ probability densities $g_1,\dots,g_K$ satisfying $g_k(\xVec)>0$ whenever $\phi(\xVec)\fX(\xVec)\neq0$, almost everywhere, and $\V_{g_k}\left(\phi(\xRandVec)\fX(\xRandVec)/g_k(\xRandVec)\right)<+\infty$ for every $k$, and a vector $\alphaVec = (\alpha_k)_{k\in\intlbracket 1,K\intrbracket}\in(\R_+^*)^K$ such that $\sum_{k=1}^K \alpha_k=1$, we have \cite{owen2000safe,he2014optimal}:
\begin{equation}
N\V_{g_{\alphaVec}}\left(\widehat{\eta}_{\text{ISCV}}(\beta^\star;g_\alphaVec,g_k)\right) = \V_{g_{\alphaVec}}\left(\dfrac{\phi\left(\xRandVec\right)\fX\left(\xRandVec\right)-\beta^\star g_k\left(\xRandVec\right)}{g_{\alphaVec}\left(\xRandVec\right)}\right) \leq \alpha_k^{-1}\V_{g_k}\left(\dfrac{\phi\left(\xRandVec\right)\fX\left(\xRandVec\right)}{g_k\left(\xRandVec\right)}\right),
\end{equation}where $g_\alphaVec=\sum_{k=1}^K \alpha_kg_k$. In other words, this inequality ensures that if one component $g_{k_0}$ of the mixture distribution $g_{\alphaVec}$ is well-suited to the problem of estimating the expectation $\eta$, then the variance of the classical IS--CV estimator of an expectation using $g_{k_0}$ as control function would be small, provided that $\alpha_{k_0}$ is not too small.

Motivated by this bound, a natural choice for the common auxiliary sampling distribution used by the rank-based and nearest-neighbour-based estimators of the expectations of interest is a mixture. More precisely, let $U_K = \{u_1,\dots,u_K\}$ be a subset of $\dMultiSetBar$ consisting of the subsets for which we will estimate the closed Sobol index. For example, when we are interested in estimating the $d$ first-order Sobol indices, we have $U_K = \{\{1\},\dots,\{d\}\}$ whereas $U_K = \{\{1\},\dots,\{d\}, -\{1\},\dots,-\{d\}\}$ when we want to estimate the total-order Sobol indices in addition. In that case, the proposed unique auxiliary sampling distribution is given by:\begin{equation}
    g_\alphaVec = \sum_{k=1}^K \alpha_k g_{\widehat{\thetaVec}_{N_0}^{(u_k)}} + \alpha_{K+1} g_{\widehat{\thetaVec}_{N_0}^{(\eta)}} + \alpha_{K+2} g_{\widehat{\thetaVec}_{N_0}^{(\eta^{(2)})}},
\end{equation} where the coefficients $(\alpha_k)_{k\in\intlbracket 1,K+2\intrbracket}\in(\R_+^*)^{K+2}$ are positive and sum up to $1$. 

The main challenge is to choose the coefficients $\alphaVec$ of the mixture, which can have a major impact on the variance of the estimators. To do so, we adopt the same framework as in \cite{demange2023efficient}, namely by considering the joint estimation of multiple expectations. The performance criterion is a weighted sum of the variances of the IS--CV contributions associated with these expectations, using exact Pick--Freeze pairs for the conditional quantities $\eta_u$. We use this criterion to select the coefficients $\alphaVec$, and the optimisation problem to solve is given by:
\begin{multline}\label{eq:var_galpha}
    \underset{\alphaVec}{\argmin} \sum_{k=1}^K \lambda_k\V_{g_\alphaVec}\left(W_{u_k}\left(\xRandVec\right)W_{u_k}\left(\xRandVec^{u_k}\right) - \beta_{u_k}H_{u_k}\left(\xRandVec;g_{\widehat{\thetaVec}_{N_0}^{(u_k)} }\right)H_{u_k}\left(\xRandVec^{u_k};g_{\widehat{\thetaVec}_{N_0}^{(u_k)}}\right)\right) \\ + \lambda_{K+1}\V_{g_{\alphaVec}}\left(\dfrac{\phi\left(\xRandVec\right)\fX\left(\xRandVec\right)-\beta_\eta g_{\widehat{\thetaVec}_{N_0}^{(\eta)}}\left(\xRandVec\right)}{g_{\alphaVec}\left(\xRandVec\right)}\right) + \lambda_{K+2}\V_{g_{\alphaVec}}\left(\dfrac{\phi\left(\xRandVec\right)^2\fX\left(\xRandVec\right)-\beta_{\eta^{(2)}} g_{\widehat{\thetaVec}_{N_0}^{(\eta^{(2)})}}\left(\xRandVec\right)}{g_{\alphaVec}\left(\xRandVec\right)}\right),
\end{multline}where $(\lambda_k)_{k\in\intlbracket 1,K+2\intrbracket}\in\R_+^{K+2}$ are non-negative coefficients that control the importance given to each expectation.

\begin{remark}
The mixture weights should not be interpreted as an optimal allocation for the final Sobol index estimator. Since a Sobol index is a ratio involving $\eta_u$, $\eta$ and $\eta^{(2)}$, its variance also depends on the covariances between the corresponding estimators. Optimising the asymptotic variance of this ratio would require accounting for these covariances and the dependence induced by the rank-based and nearest-neighbour constructions, which is beyond the scope of this work. We instead use a simpler criterion, with fixed weights $\lambda_k$ reflecting the relative importance of the expectations entering the sensitivity analysis, and select the mixture coefficients $\alpha_k$ by minimising this criterion. The auxiliary densities associated with $\eta$ and $\eta^{(2)}$ are thus included in the mixture, while the main focus remains on the quantities $\eta_u$, which are the most difficult to estimate. This criterion provides a practical choice of mixture coefficients without guaranteeing optimality for the Sobol ratio.
\end{remark}

To solve this problem, we recall that we have at our disposal an i.i.d. $N_0$-sample distributed according to $\fX$. Then, we need to rewrite \eqref{eq:var_galpha} as an expectation over $\fX$ to be able to use its empirical counterpart. Moreover, we also need a prior estimation of the control parameters $(\beta_{u_1},\dots,\beta_{u_K},\beta_\eta,\beta_{\eta^{(2)}})$. Since \Thmref{thm:optimal_iscv} ensures that the optimal control parameters are the expectations to estimate in the oracle setting, we rely on Monte Carlo estimators from \eqref{eq:sobolPFrank} or \eqref{eq:PF_KNN} to get prior estimates $(\widehat{\eta}_{u_1}^{(0)},\dots,\widehat{\eta}_{u_K}^{(0)},\widehat{\eta}^{(0)},\widehat{\eta^{(2)}}^{(0)})$ based on the available $N_0$-sample, which we use as practical choices for the control parameters. For the change of measure below, we additionally assume that all fitted control densities vanish almost everywhere on $\{\xVec\in\mathbb{X}:\fX(\xVec)=0\}$. Under this assumption, and with these control parameters held fixed, the optimisation problem in \eqref{eq:var_galpha} is equivalent to: \begin{multline}\label{eq:optim_alpha}
    \underset{\alphaVec}{\argmin} \E_\fX\left[\sum_{k=1}^K \lambda_k\dfrac{\left(W_{u_k}\left(\xRandVec\right)W_{u_k}\left(\xRandVec^{u_k}\right) - \widehat{\eta}_{u_k}^{(0)}H_{u_k}\left(\xRandVec;g_{\widehat{\thetaVec}_{N_0}^{(u_k)}}\right)H_{u_k}\left(\xRandVec^{u_k};g_{\widehat{\thetaVec}_{N_0}^{(u_k)}}\right)\right)^2}{\overline{W_{u_k}}\left(\xRandVec\right)\overline{W_{u_k}}\left(\xRandVec^{u_k}\right)}\right] \\ + \lambda_{K+1}\E_\fX\left[\dfrac{\left(\phi\left(\xRandVec\right)\fX\left(\xRandVec\right)-\widehat{\eta}^{(0)}g_{\widehat{\thetaVec}_{N_0}^{(\eta)}}\left(\xRandVec\right)\right)^2}{g_{\alphaVec}\left(\xRandVec\right)\fX\left(\xRandVec\right)}\right] \\ + \lambda_{K+2}\E_\fX\left[\dfrac{\left(\phi\left(\xRandVec\right)^2\fX\left(\xRandVec\right)-\widehat{\eta^{(2)}}^{(0)}g_{\widehat{\thetaVec}_{N_0}^{(\eta^{(2)})}}\left(\xRandVec\right)\right)^2}{g_{\alphaVec}\left(\xRandVec\right)\fX\left(\xRandVec\right)}\right],
\end{multline}where $$\overline{W_u}\left(\xRandVec\right) = \dfrac{\fX\left(\xRandVec\right)}{g_\alphaVec\left(\xRandVec\right)}\sqrt{\dfrac{{g_\alphaVec}_u\left(\xRandVec_u\right)}{\fX_u\left(\xRandVec_u\right)}}.$$
\eqref{eq:optim_alpha} can be practically solved by using its empirical counterpart, either using the rank-based estimators when considering the first-order Sobol indices or the nearest-neighbour-based estimators otherwise. However, because of the dependency on $\alphaVec$ in both the numerator and the denominator, no convexity result similar to that of \cite{he2014optimal} could be established for this problem.

\begin{remark}
    As explained in \Secref{ssec:sobol_est}, estimating the $d$ first-order Sobol indices requires the estimation of $d+2$ expectations, namely $\eta_i$ for all $i\in\intlbracket 1,d\intrbracket$ as well as $\eta$ and $\eta^{(2)}$. Then, the mixture sampling distribution is composed of $d+2$ components. When we are interested in estimating in addition the total-order Sobol indices, this number goes up to $2d+2$. However, when estimating the Shapley effects with the subset aggregation procedure, the number of expectations to estimate, and so the number of components in the mixture, is $2^d$ and can become computationally intractable when $d$ increases. To overcome this limitation, one solution can be to uniformly pick $n_{\text{mix}}\ll 2^d$ distributions among the family $(g_{\widehat{\thetaVec}_{N_0}^{(u)}})_{u\in\dMultiSetBar}$, add $g_{\widehat{\thetaVec}_{N_0}^{(\eta)}}$ and $g_{\widehat{\thetaVec}_{N_0}^{(\eta^{(2)})}}$, and to build the corresponding mixture composed of $n_{\text{mix}}+2$ components. Another solution is proposed below.
\end{remark}

\subsubsection{A simpler auxiliary sampling distribution}
\label{sssec:galpha_gopt}

One may ask whether a simpler auxiliary sampling density can be used while still improving the estimation. A natural choice is $\gopt\left(\xVec\right)\propto \phi\left(\xVec\right)\fX(\xVec)$. This choice is motivated by its simplicity and its optimality for estimating $\eta$. In the following, we show that using $\gopt$ reduces the variance of the Pick--Freeze contributions associated with $\eta_u$ compared to those obtained under $\fX$.

\begin{proposition}\label{prop:variance_gmu_pf}
Recall that $\phi$ is assumed to be non-negative, and assume that $0<\eta=\E_\fX\left(\phi\left(\xRandVec\right)\right)<\infty$. The optimal importance sampling density for estimating $\eta$ is given by (see \Secref{ss:is}):
\begin{equation}
    \gopt\left(\xVec\right)=\frac{\phi\left(\xVec\right)\fX\left(\xVec\right)}{\eta}.
\end{equation}
Then, for every $u\in\dMultiSetBar$ such that $\E_\fX\left[\phi(\xRandVec)^2\phi(\xRandVec^u)^2\right]<\infty$, we have:
\begin{equation}
    \V_{\gopt}\!\left(W_u(\xRandVec)W_u(\xRandVec^u)\right) \leq \V_{\fX}\!\left(\phi(\xRandVec)\phi(\xRandVec^u)\right),
\end{equation}
where each Pick--Freeze pair is constructed under the density indicated by the corresponding variance.
\end{proposition}

\begin{proof}
    See Appendix~\ref{app:variance_gmu_pf}.
\end{proof}

Recall that $g_{\widehat{\thetaVec}_{N_0}^{(\eta)}}$ is a parametric approximation of $\gopt$ (see \Secref{ssec:approx_control_func}). This result motivates considering $g_{\widehat{\thetaVec}_{N_0}^{(\eta)}}$ as the common auxiliary sampling distribution, although the variance comparison does not directly extend to the fitted density or to the rank-based and nearest-neighbour-based estimators. A practical refinement could be to consider the mixture composed of $g_{\widehat{\thetaVec}_{N_0}^{(\eta)}}$ and $g_{\widehat{\thetaVec}_{N_0}^{(\eta^{(2)})}}$, to take into account the expectation $\eta^{(2)}$. In that case, the coefficients $\alpha_1$ and $\alpha_2$ of the mixture can be computed in the same way as in the previous section.

\subsection{Final estimates}

The last step is to compute the final IS--CV estimates of the expectations of interest using both importance sampling and control variates. The learning stage, performed on the initial sample drawn from $\fX$, has provided the control densities $(g_{\widehat{\thetaVec}_{N_0}^{(u_1)}},\dots,g_{\widehat{\thetaVec}_{N_0}^{(u_K)}},g_{\widehat{\thetaVec}_{N_0}^{(\eta)}},g_{\widehat{\thetaVec}_{N_0}^{(\eta^{(2)})}})$ and the common sampling mixture $g_\alphaVec$, which are all held fixed from now on. Since the initial sample has already been used to fit these densities, the control coefficients are estimated on the new sample drawn from $g_\alphaVec$, jointly with the expectations of interest. This generally introduces a negligible finite-sample bias \cite{mcbook}, which adds to the bias of the rank-based and nearest-neighbour approximations.

Here, we describe the approach of \cite{leluc2022quadrature}. For each expectation, it consists in jointly estimating both the control parameter and the final estimate by solving a least-squares optimisation problem. More precisely, by considering the same formalism as \Secref{ssec:cv}, let us consider the following optimisation problem:
\begin{equation}
    \left(\widehat{a}_N,\widehat{\beta}_N\right) \in \underset{(a,\beta)\in\R\times\R}{\argmin} \sum_{n=1}^N\left(\dfrac{\phi\left(\xRandVec^{(n)}\right)\fX\left(\xRandVec^{(n)}\right)-\beta h\left(\xRandVec^{(n)}\right)}{g\left(\xRandVec^{(n)}\right)} + \beta I_h - a\right)^2,\qquad \xRandVec^{(n)}\overset{\mathrm{i.i.d.}}{\sim}g.
\end{equation}
Then, the IS--CV estimator is well defined provided the first component $\widehat{a}_N$ is unique and satisfies in that case $\widehat{a}_N = \widehat{\eta}_{\text{ISCV}}(\widehat{\beta}_N;g,h)$. This uniqueness condition holds if and only if there does not exist $\beta\in\R$ such that $\beta\left(h\left(\xRandVec^{(n)}\right)/g\left(\xRandVec^{(n)}\right)-I_h\right) = 1$ for all $n\in\intlbracket 1,N\intrbracket$. Under their stated assumptions, the authors of \cite{leluc2022quadrature} establish a concentration inequality for their estimator.

We decided to adapt and use this joint procedure to compute the final estimates of the expectations of interest because it does not require any additional sampling to compute both the control parameters and the estimates. Therefore, for an i.i.d. $N_1$-sample $(\widetilde{\xRandVec}^{(n)})_{n\in\intlbracket 1,N_1\intrbracket}\sim g_\alphaVec$, the proposed new rank-based estimator of $\eta_i$ for $i\in\intlbracket 1,d\intrbracket$ is the first component of a minimiser, provided this component is unique, of:
\begin{equation}\label{eq:optim_is_cv_rank}
     \underset{(a,\beta)\in\R\times\R}{\argmin}\sum_{n=1}^{N_1-1} \left(W_i\left(\widetilde{\xRandVec}^{(\pi_i(n))}\right)W_i\left(\widetilde{\xRandVec}^{(\pi_i(n+1))}\right) - \beta H_i\left(\widetilde{\xRandVec}^{(\pi_i(n))};g_{\widehat{\thetaVec}_{N_0}^{(i)}}\right)H_i\left(\widetilde{\xRandVec}^{(\pi_i(n+1))};g_{\widehat{\thetaVec}_{N_0}^{(i)}}\right) + \beta -a\right)^2.
\end{equation}
Similarly, for all $u\in\dMultiSetBar$, the new nearest-neighbour-based estimator of $\eta_u$ is the first component of a minimiser, provided this component is unique, of:
\begin{equation}\label{eq:optim_is_cv_knn}
     \underset{(a,\beta)\in\R\times\R}{\argmin}\sum_{n=1}^{N_1} \left(W_u\left(\widetilde{\xRandVec}^{\left(\voisins{u}(n,1)\right)}\right)W_u\left(\widetilde{\xRandVec}^{\left(\voisins{u}(n,2)\right)}\right) - \beta H_u\left(\widetilde{\xRandVec}^{\left(\voisins{u}(n,1)\right)};g_{\widehat{\thetaVec}_{N_0}^{(u)}}\right)H_u\left(\widetilde{\xRandVec}^{\left(\voisins{u}(n,2)\right)};g_{\widehat{\thetaVec}_{N_0}^{(u)}}\right) + \beta -a\right)^2,
\end{equation}where both $\pi_i$ and $\voisins{u}$ are computed on the sample $(\widetilde{\xRandVec}^{(n)})_{n\in\intlbracket 1,N_1\intrbracket}$.

Then, by applying in addition the same procedure to $\eta$ and $\eta^{(2)}$, we can get rank-based or nearest-neighbour-based estimates of the closed Sobol indices using \eqref{eq:PF} or \eqref{eq:PF_dep}, and thus of the Sobol indices and Shapley effects for variance-based global sensitivity analysis using both importance sampling and control variates. Finally, the proposed methodology is summarised in pseudocode in \Algref{algo:iscv}.
\begin{algorithm}[h]
    \caption{IS--CV estimation of sensitivity indices with a unique auxiliary sampling distribution}\label{algo:iscv}
    \begin{algorithmic}[1]
        \Require $\phi$, $\fX$, $N_0$, $N_1$, $U_K\subseteq \dMultiSetBar$, parametric family $\{g_{\thetaVec}\}_{\thetaVec\in\Theta}$, $\left(\lambda_k\right)_{k\in\intlbracket 1,K+2\intrbracket}$
        \State Draw an i.i.d. sample $\left(\xRandVec^{(n)}\right)_{n\in\intlbracket 1,N_0\intrbracket}\sim \fX$
        \ForAll{$u\in U_K$}
        \State Compute prior estimate $\widehat{\eta}^{(0)}_u$ of $\eta_u$ using \eqref{eq:sobolPFrank} or \eqref{eq:PF_KNN}
        \State Estimate the parameter $\widehat{\thetaVec}^{(u)}_{N_0}$ of the control density function with \eqref{eq:ce_rank} or \eqref{eq:ce_knn}
        \EndFor
        \State Estimate preliminary values $\widehat{\eta}^{(0)}$ and $\widehat{\eta^{(2)}}^{(0)}$ of $\eta$ and $\eta^{(2)}$ from the same sample
        \State Estimate the parameters $\widehat{\thetaVec}^{(\eta)}_{N_0}$ and $\widehat{\thetaVec}^{(\eta^{(2)})}_{N_0}$ of the associated control density functions $g_{\widehat{\thetaVec}^{(\eta)}_{N_0}}$ and $g_{\widehat{\thetaVec}^{(\eta^{(2)})}_{N_0}}$
        \State Compute the mixture parameter $\alphaVec$ by solving the empirical counterpart of \eqref{eq:optim_alpha}
        \State Build the unique auxiliary sampling density $g_\alphaVec$
        \State Draw a new i.i.d. sample $\left(\widetilde{\xRandVec}^{(n)}\right)_{n\in\intlbracket 1,N_1\intrbracket}\sim g_{\alphaVec}$
        \ForAll{$u\in U_K$}
        \State Compute the final IS--CV estimate $\widehat{\eta}_{u,\mathrm{ISCV}}^{\bullet}$ (with $\bullet\in\{\text{rank},\text{kNN}\}$) of $\eta_u$ as the first component of the minimiser of \eqref{eq:optim_is_cv_rank} or \eqref{eq:optim_is_cv_knn}
        \EndFor
        \State Compute the IS--CV estimators $\widehat{\eta}_{\mathrm{ISCV}}$ and $\widehat{\eta}_{\mathrm{ISCV}}^{(2)}$ of the expectations $\eta$ and $\eta^{(2)}$
        \State Compute the corresponding estimates of the Sobol and/or Shapley indices from the previous estimates
        \State \Return Final IS--CV estimates of the sensitivity indices
    \end{algorithmic}
\end{algorithm}
\FloatBarrier

\section{Numerical applications}
\label{sec:numerical_experiments}

In order to illustrate the practical benefits of the proposed methodology, this section aims to evaluate numerically the performances of the suggested estimators of the variance-based sensitivity indices on various test functions and to compare them to the performances of the existing estimators. The code to reproduce the numerical experiments is publicly available at: \url{https://github.com/Julien6431/SobolRanks_ISCV}.

Let us introduce the adopted numerical parameters that will be used in the following: \begin{itemize}
    \item $\Nmax = 2\times 10^4$ which represents the total number of calls to the functions,
    \item each of the IS auxiliary distributions $g_\thetaVec$ will be picked in the Gaussian family,
    \item we use the Sequential Least SQuares Programming (SLSQP) algorithm \cite{kraft1988software} to solve the optimisation problem in \eqref{eq:optim_alpha}, because it is well-suited for bounded and constrained problems, and we use $\lambda_k=1$ for all $k\in\intlbracket 1,K+2\intrbracket$,
    \item $n_{rep} = 100$ realisations of each estimator to represent the results as boxplots.
\end{itemize}

The following numerical analysis compares the proposed estimators with standard reference procedures under a fixed computational budget $\Nmax$. For our estimators, we will divide the available budget in two: $N_0=\Nmax/2$ points for the initial sample and $N_1=\Nmax/2$ points for the new sample. For first-order Sobol indices, we include the rank-based estimator, computed with the full budget $N=\Nmax$. We also consider the classical Saltelli Pick--Freeze estimator, using the \openturns \cite{baudin2026openturns} implementation of the Homma--Saltelli procedure~\cite{saltelli2002making}. When only first-order indices are estimated, the Saltelli design is generated with $N=\Nmax/(d+1)$ to reach $\Nmax$ total calls to the model, whereas for the joint estimation of first-order and total-order indices we use $N=\Nmax/(d+2)$ for the same purpose. For the first-order indices, we also consider the \textit{Ranks optimal IS} estimator derived from \cite{boucharif2025importance}, which uses one auxiliary distribution per index. An initial sample of size $\Nmax/2$ drawn from $\fX$ gives a Gaussian approximation of each $\gopti$ by using \eqref{eq:ce_rank}. Then, for each $i\in\intlbracket 1,d\intrbracket$, $\Nmax/(2d)$ points are drawn from $g_{\widehat{\thetaVec}_{N_0}^{(i)}}$ to estimate $\eta_i$ by importance sampling, while $\eta$ and $\eta^{(2)}$ are estimated with all these points seen as a sample from a Gaussian mixture. For Shapley effects, we compare against the Pick--Freeze estimator in \eqref{eq:PF_est_shap} and using the subset aggregation procedure, since the dimensions considered here are moderate, with $N_\V=N_{\max}/2$ for estimating $\V(Y)$ and for all $u\in\dMultiSetBar$, $N_u = \left\lfloor N_\V/(2(2^d-2)) \right\rfloor$ so that all non-empty strict subsets are explored within the prescribed computational budget. Finally, we include the $k$-nearest-neighbour Shapley estimators from \cite{broto2020variance} using the full sample size $N=\Nmax$.

As the unique auxiliary sampling distribution $g_\alphaVec$, we use the mixture of the $d+2$ control densities for the first-order Sobol indices only, the mixture of $g_{\widehat{\thetaVec}_{N_0}^{(\eta)}}$ and $g_{\widehat{\thetaVec}_{N_0}^{(\eta^{(2)})}}$ for the joint estimation of the first- and total-order Sobol indices, and $g_{\widehat{\thetaVec}_{N_0}^{(\eta)}}$ alone for the Shapley effects (see Section~\ref{sssec:galpha_gopt}). Finally, since the nearest neighbours are defined with the Euclidean distance, they depend on the scales of the inputs. Thus, as in the Appendix of \cite{demange2023shapley}, each input $X_i$ is first standardised with its theoretical or empirical mean and standard deviation for all the nearest-neighbour-based estimators, both the proposed IS--CV kNN estimator and the Pick--Freeze kNN estimator. For the former, the whole procedure, including the learning stage, is applied to the standardised inputs. This affine transformation of each input does not change the sensitivity indices.

\subsection{Fire spread model}
\label{ssec:fire_spread}

First, we consider Rothermel's model introduced in \cite{rothermel1972mathematical}, a semi-physical model which aims at modelling the spread of forest fires. It has two main outputs: the rate of spread of a point in the fire front and the reaction intensity. The initial equations from \cite{rothermel1972mathematical} have been modified several times since their introduction and in the present study, we adopt the point of view of \cite{salvador2001global} and \cite{song2016shapley}. In the same way, we take into account the modifications of \cite{albini1976estimating} on the net fuel loading and the optimum reaction velocity and the modifications of \cite{catchpole1991modelling} on the moisture damping coefficient and the heat of preignition. In addition, we adopt as well the modifications of the marginal input distributions introduced and explained in \cite{song2016shapley}.

The model considered in the present article has $10$ input variables grouped in the random input vector $\xRandVec = \left(\delta,\sigma,h,\rho_p,m_l,m_d,S_T,U,\mathrm{tan} \ \varphi,P\right)$ and whose physical meanings as well as their marginal distributions are given in Table \ref{table:distr_fire_spread}. Reference values of the sensitivity indices are computed using the existing Pick--Freeze estimators with a large Monte Carlo sample of size $10^6$.

\begin{table}[htbp]
    \centering
    \caption{Distributions of each input variable of the fire spread example. D.W.: dry weight - MIN: mineral weight - $\mathrm{N}\left(\mu,\sigma\right)$: the 1-dimensional normal distribution with mean $\mu\in\R$ and standard deviation $\sigma>0$ -  $a\mathrm{LogN}\left(\mu,\sigma\right)$: the distribution of $a\exp\left(A\right)$ with $A$ a 1-dimensional normal random variable of mean $\mu\in\mathbb{R}$ and standard deviation $\sigma>0$.}
    \label{table:distr_fire_spread}
    \scriptsize
    \begin{tabular}{|c|l l l|}
        \toprule
        &Input variable & Symbol and unit & Distribution    \\
        \midrule
        1&Fuel depth & $\delta$ ($\mathrm{cm}$) & $\mathrm{LogN}\left(2.19,0.517\right)$  \\ 
         2&Fuel particle area-to-volume ratio & $\sigma$ ($\mathrm{cm}^{-1}$) & $\mathrm{LogN}\left(3.31,0.294\right)$ \\
         3&Fuel particle low heat content & $h$ ($\mathrm{Kcal.kg}^{-1}$) & $\mathrm{LogN}\left(8.48,0.063\right)$  \\
         4&Oven-dry particle density & $\rho_p$ ($\mathrm{D.W.g.cm}^{-3}$) & $\mathrm{LogN}\left(-0.592,0.219\right)$  \\
         5&Moisture content of the live fuel & $m_l$ ($\mathrm{H_2OgD.W.g}^{-1}$) & $\mathrm{N}\left(1.18,0.377\right)$  \\ 
         6&Moisture content of the dead fuel & $m_d$ ($\mathrm{H_2OgD.W.g}^{-1}$) & $\mathrm{N}\left(0.19,0.047\right)$ \\
         7&Fuel particle total mineral content & $S_T$ ($\mathrm{MIN.gD.W.g}^{-1}$) & $\mathrm{N}\left(0.049,0.011\right)$ \\
         8&Wind speed at midflame height & $U$ ($\mathrm{km.h}^{-1}$) & $6.9\mathrm{LogN}\left(1.0174,0.5569\right)$  \\
         9&Slope & $\mathrm{tan} \ \varphi$ & $\mathrm{N}\left(0.38,0.186\right)$  \\
         10&Dead fuel loading to total fuel loading & $P$ & $\mathrm{LogN}\left(-2.19,0.64\right)$ \\
        \bottomrule
    \end{tabular}
\end{table}
Moreover, in order to ensure the physical consistency of the model, the following rules are adopted:  \begin{itemize}
    \item all negative values of any input variable are rejected,
    \item all values of $S_T$ and $P$ over $1$ are rejected,
    \item all values of $\sigma$ lower than $3/0.6$ are rejected since this value is the smallest possible surface area to volume ratio for fuels with a diameter less than $6$\,mm. All values of $\sigma$ above $100\,\mathrm{cm}^{-1}$ are also rejected (see \Rmkref{rmk:truncation_sigma}).
\end{itemize} Moreover, real observations in \cite{clark2008sensitivity} highlight a negative correlation between the moisture content of the dead fuel $m_d$ and the wind speed $U$, that is, the windier it is, the less moisture the dead fuels contain. Therefore, in addition to the case of independent inputs, we consider the case where the joint distribution of $\left(m_d,U\right)$ is given by a Gaussian copula with correlation parameter $\rho_{m_d,U}=-0.8$, the other inputs remaining independent. Finally, the rate of spread according to the input parameters is obtained through the system of equations in Appendix \ref{app:fire_spread_eqs}. This output is strongly right-skewed. Indeed, with independent inputs, its median is $0.37\,\mathrm{cm.s}^{-1}$, its mean is $0.70\,\mathrm{cm.s}^{-1}$ and its $99$th percentile is $5.3\,\mathrm{cm.s}^{-1}$. Rare input configurations thus contribute strongly to the moments of the output, which makes this model a natural candidate for variance reduction methods.

\begin{remark}\label{rmk:truncation_sigma}
    In \cite{song2016shapley}, $\sigma$ is only truncated from below. However, the variance of the output is then theoretically infinite, since the model involves a factor of the form $\exp(c\sqrt{\sigma})$ with $c>0$ (see Appendix \ref{app:fire_spread_eqs}), whose moments are infinite when $\sigma$ is log-normally distributed. Therefore, we also truncate $\sigma$ from above at $100\,\mathrm{cm}^{-1}$, which ensures that the output has finite moments. This bound is exceeded with probability $5\times 10^{-6}$ only, so that its numerical impact is negligible.
\end{remark}

The rejection rules above restrict the inputs to a subset of $\R^{10}$, whereas the proposed estimators sample from Gaussian densities, which may generate points where the model is not defined. We therefore apply all the estimators in a Gaussian latent space by setting:
\begin{equation}\label{eq:fire_latent}
    X_i = F_i^{-1}\left(\Phi\left(Z_i\right)\right) \quad\mbox{for all}\quad i\in\intlbracket 1,10\intrbracket, \qquad\mbox{where}\qquad \boldsymbol{Z}\sim\mathcal{N}\left(\zeroVec,\boldsymbol{R}\right),
\end{equation}
where $F_i$ is the cumulative distribution function of the $i$-th truncated input, $\Phi$ that of the standard normal distribution, and $\boldsymbol{R}$ is the identity matrix except for the entries associated with $\left(m_d,U\right)$, equal to $\rho_{m_d,U}$ in the dependent case. The latent model is then defined on the whole space $\R^{10}$. Since the Sobol indices and the Shapley effects are invariant under bijections applied to each input individually, they are unchanged.

\begin{table}[htbp]
    \centering
    \caption{First-order Sobol indices for the fire spread model with independent inputs. Results are reported as empirical mean $\pm$ standard deviation over $100$ independent replications.}
    \label{tab:fire_sobol_first}
    \scriptsize
    \begin{tabular}{cccccc}
        \toprule
        Index       & Reference & Pick--Freeze         & Ranks               & Ranks IS--CV        & Ranks optimal IS     \\
        \midrule
        $\Sob_1$    & $0.0887$  & $0.0994 \pm 0.0663$  & $0.0952 \pm 0.0200$ & $0.0876 \pm 0.0083$ & $0.0885 \pm 0.0118$  \\
        $\Sob_2$    & $0.0657$  & $0.0720 \pm 0.0465$  & $0.0689 \pm 0.0200$ & $0.0639 \pm 0.0056$ & $0.0628 \pm 0.0190$  \\
        $\Sob_3$    & $0.0012$  & $-0.0017 \pm 0.0203$ & $0.0010 \pm 0.0076$ & $0.0007 \pm 0.0049$ & $0.0012 \pm 0.0069$  \\
        $\Sob_4$    & $0.0000$  & $-0.0030 \pm 0.0203$ & $0.0003 \pm 0.0067$ & $0.0000 \pm 0.0040$ & $0.0003 \pm 0.0091$  \\
        $\Sob_5$    & $0.1324$  & $0.1587 \pm 0.1655$  & $0.1250 \pm 0.0410$ & $0.1308 \pm 0.0170$ & $0.1223 \pm 0.0501$  \\
        $\Sob_6$    & $0.0963$  & $0.1058 \pm 0.0557$  & $0.1005 \pm 0.0206$ & $0.0936 \pm 0.0091$ & $0.0971 \pm 0.0140$  \\
        $\Sob_7$    & $0.0010$  & $-0.0017 \pm 0.0204$ & $0.0010 \pm 0.0072$ & $0.0012 \pm 0.0046$ & $-0.0002 \pm 0.0067$ \\
        $\Sob_8$    & $0.0940$  & $0.1101 \pm 0.0596$  & $0.1017 \pm 0.0192$ & $0.0953 \pm 0.0082$ & $0.0924 \pm 0.0208$  \\
        $\Sob_9$    & $0.0011$  & $-0.0016 \pm 0.0205$ & $0.0010 \pm 0.0070$ & $0.0012 \pm 0.0048$ & $0.0010 \pm 0.0085$  \\
        $\Sob_{10}$ & $0.0268$  & $0.0310 \pm 0.0322$  & $0.0287 \pm 0.0122$ & $0.0271 \pm 0.0059$ & $0.0260 \pm 0.0122$  \\
        \bottomrule
    \end{tabular}
\end{table}

\begin{table}[htbp]
    \centering
    \renewcommand{\arraystretch}{1.2}
    \caption{Joint estimation of the first- and total-order Sobol indices for the fire spread model with independent inputs. Results are reported as empirical mean $\pm$ standard deviation over $100$ independent replications.}
    \label{tab:fire_sobol_joint}
    \scriptsize
    \setlength{\tabcolsep}{3pt}
    \begin{tabular}{cccc@{\hspace{1.5em}}cccc}
        \toprule
        \multicolumn{4}{c}{First-order indices} & \multicolumn{4}{c}{Total-order indices} \\
        \cmidrule(r){1-4}\cmidrule(l){5-8}
        Index       & Reference & Pick--Freeze        & IS--CV kNN          & Index         & Reference & Pick--Freeze        & IS--CV kNN          \\
        \midrule
        $\Sob_1$    & $0.0887$  & $0.0985 \pm 0.0472$ & $0.0904 \pm 0.0168$ & $\Sob_1^T$    & $0.2851$  & $0.2587 \pm 0.2038$ & $0.4206 \pm 0.0378$ \\
        $\Sob_2$    & $0.0657$  & $0.0725 \pm 0.0519$ & $0.0647 \pm 0.0123$ & $\Sob_2^T$    & $0.2933$  & $0.2349 \pm 0.2411$ & $0.4144 \pm 0.0396$ \\
        $\Sob_3$    & $0.0012$  & $0.0024 \pm 0.0252$ & $0.0015 \pm 0.0109$ & $\Sob_3^T$    & $0.0051$  & $0.0093 \pm 0.0294$ & $0.1855 \pm 0.0525$ \\
        $\Sob_4$    & $0.0000$  & $0.0009 \pm 0.0248$ & $0.0006 \pm 0.0080$ & $\Sob_4^T$    & $0.0006$  & $0.0010 \pm 0.0133$ & $0.1839 \pm 0.0419$ \\
        $\Sob_5$    & $0.1324$  & $0.1393 \pm 0.1033$ & $0.1281 \pm 0.0365$ & $\Sob_5^T$    & $0.3438$  & $0.2690 \pm 0.1928$ & $0.4224 \pm 0.0377$ \\
        $\Sob_6$    & $0.0963$  & $0.1089 \pm 0.0554$ & $0.0952 \pm 0.0156$ & $\Sob_6^T$    & $0.2735$  & $0.2623 \pm 0.1659$ & $0.4222 \pm 0.0377$ \\
        $\Sob_7$    & $0.0010$  & $0.0018 \pm 0.0257$ & $0.0027 \pm 0.0118$ & $\Sob_7^T$    & $0.0045$  & $0.0042 \pm 0.0304$ & $0.1877 \pm 0.0461$ \\
        $\Sob_8$    & $0.0940$  & $0.1043 \pm 0.0526$ & $0.0966 \pm 0.0117$ & $\Sob_8^T$    & $0.3734$  & $0.3921 \pm 0.1738$ & $0.4838 \pm 0.0487$ \\
        $\Sob_9$    & $0.0011$  & $0.0022 \pm 0.0252$ & $0.0010 \pm 0.0107$ & $\Sob_9^T$    & $0.0035$  & $0.0051 \pm 0.0155$ & $0.1805 \pm 0.0382$ \\
        $\Sob_{10}$ & $0.0268$  & $0.0301 \pm 0.0324$ & $0.0254 \pm 0.0098$ & $\Sob_{10}^T$ & $0.0833$  & $0.0946 \pm 0.1246$ & $0.2496 \pm 0.0410$ \\
        \bottomrule
    \end{tabular}
\end{table}

\begin{figure}[htbp]
    \centering
    \includegraphics[width=.9\linewidth]{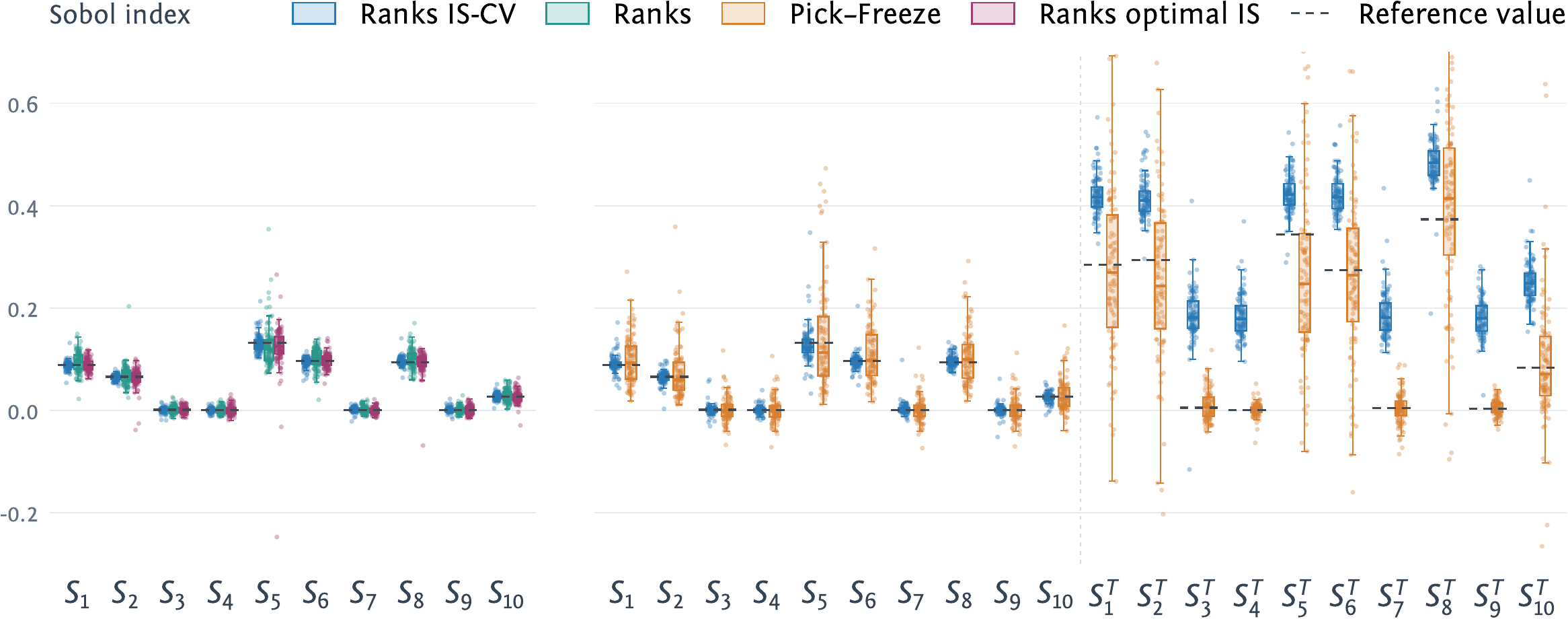}
    \caption{First-order Sobol indices estimated alone (left) and jointly with total-order indices (right) for the fire spread model. For readability, the Pick--Freeze estimator is only shown in the right panel, see Table~\ref{tab:fire_sobol_first}, and the vertical axis is truncated to $[-0.3,0.7]$.}
    \label{fig:fire_sobol}
\end{figure}

For the first-order Sobol indices, Figure~\ref{fig:fire_sobol} and Tables~\ref{tab:fire_sobol_first} and \ref{tab:fire_sobol_joint} show that $m_l$, $m_d$, $U$, $\delta$ and $\sigma$ are the most influential inputs. The heavy tail of the output strongly penalises the estimators based on samples drawn from $\fX$: the Pick--Freeze estimator is very dispersed, and the rank estimator exhibits isolated estimates far from the reference values. Importance sampling corrects this behaviour by drawing more points in the region of large outputs, which drives the variance of the output. Thus, the Ranks optimal IS estimator reaches the accuracy of the rank estimator, although each $\eta_i$ is estimated with only $\Nmax/(2d)$ points. The proposed Ranks IS--CV estimator gives the most accurate estimates, with a negligible bias and a much smaller variance than all the other estimators, since its auxiliary sample is shared by all the indices and the control variates further reduce the variance. These conclusions hold whether the first-order indices are estimated alone or jointly with the total-order indices. For the total-order indices, the IS--CV estimator reduces the dispersion compared with Pick--Freeze for the influential inputs but not for those whose total effect is negligible. Moreover, it exhibits a large positive bias for all the inputs whereas the Pick--Freeze estimator is much less biased. This bias is likely due to the nearest-neighbour approximation performed in the complementary input space, whose dimension is $d-1=9$, and the variance reduction, where it occurs, does not compensate for it at this budget. The proposed approach is thus reliable for first-order indices, but total-order estimation is affected by the curse of dimensionality.

\begin{table}[htbp]
    \centering
    \caption{Shapley effects for the fire spread model with independent inputs. Results are reported as empirical mean $\pm$ standard deviation over $100$ independent replications.}
    \label{tab:fire_shapley_indep}
    \small
    \begin{tabular}{ccccc}
        \toprule
        Index        & Reference & Pick--Freeze         & Pick--Freeze kNN    & IS--CV kNN          \\
        \midrule
        $\Shap_1$    & $0.1782$  & $0.1984 \pm 0.4499$  & $0.1574 \pm 0.0138$ & $0.1703 \pm 0.0062$ \\
        $\Shap_2$    & $0.1533$  & $0.2299 \pm 0.8075$  & $0.1355 \pm 0.0111$ & $0.1507 \pm 0.0060$ \\
        $\Shap_3$    & $0.0038$  & $0.0376 \pm 0.3973$  & $0.0408 \pm 0.0098$ & $0.0167 \pm 0.0046$ \\
        $\Shap_4$    & $0.0018$  & $0.0625 \pm 0.4831$  & $0.0382 \pm 0.0087$ & $0.0142 \pm 0.0037$ \\
        $\Shap_5$    & $0.2173$  & $0.1105 \pm 0.7932$  & $0.1504 \pm 0.0249$ & $0.1871 \pm 0.0108$ \\
        $\Shap_6$    & $0.1732$  & $0.2026 \pm 0.3985$  & $0.1621 \pm 0.0165$ & $0.1724 \pm 0.0074$ \\
        $\Shap_7$    & $0.0031$  & $-0.1372 \pm 1.7013$ & $0.0392 \pm 0.0121$ & $0.0165 \pm 0.0042$ \\
        $\Shap_8$    & $0.2091$  & $0.2295 \pm 0.4086$  & $0.1694 \pm 0.0127$ & $0.1996 \pm 0.0067$ \\
        $\Shap_9$    & $0.0042$  & $-0.0129 \pm 0.6431$ & $0.0397 \pm 0.0101$ & $0.0157 \pm 0.0041$ \\
        $\Shap_{10}$ & $0.0561$  & $0.0791 \pm 0.3382$  & $0.0673 \pm 0.0096$ & $0.0568 \pm 0.0049$ \\
        \bottomrule
    \end{tabular}
\end{table}

\begin{figure}[htbp]
    \centering
    \includegraphics[width=.8\linewidth]{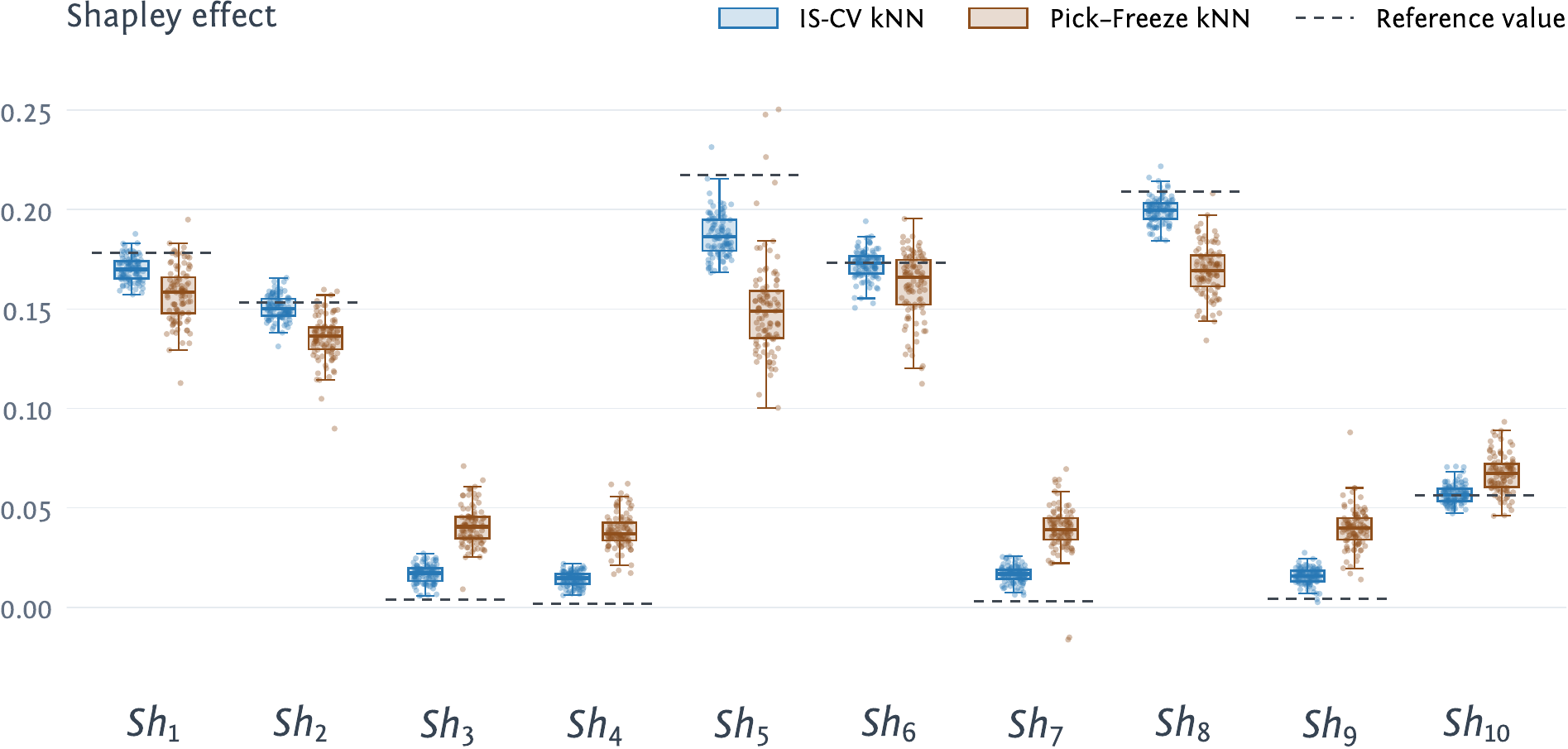}
    \caption{Shapley effects for the fire spread model with independent inputs.}
    \label{fig:fire_shap_indep}
\end{figure}

\begin{table}[htbp]
    \centering
    \caption{Shapley effects for the fire spread model with dependent inputs ($\rho_{m_d,U}=-0.8$). Results are reported as empirical mean $\pm$ standard deviation over $100$ independent replications.}
    \label{tab:fire_shapley_dep}
    \small
    \begin{tabular}{ccccc}
        \toprule
        Index        & Reference & Pick--Freeze         & Pick--Freeze kNN    & IS--CV kNN          \\
        \midrule
        $\Shap_1$    & $0.1501$  & $0.1221 \pm 1.0971$  & $0.1218 \pm 0.0145$ & $0.1407 \pm 0.0068$ \\
        $\Shap_2$    & $0.1818$  & $0.1990 \pm 1.0709$  & $0.1281 \pm 0.0159$ & $0.1730 \pm 0.0090$ \\
        $\Shap_3$    & $0.0048$  & $0.0144 \pm 1.1174$  & $0.0366 \pm 0.0152$ & $0.0136 \pm 0.0039$ \\
        $\Shap_4$    & $0.0034$  & $-0.2429 \pm 3.3452$ & $0.0346 \pm 0.0139$ & $0.0121 \pm 0.0044$ \\
        $\Shap_5$    & $0.1363$  & $-0.2196 \pm 3.3284$ & $0.1029 \pm 0.0163$ & $0.1196 \pm 0.0077$ \\
        $\Shap_6$    & $0.2262$  & $0.2316 \pm 0.9904$  & $0.2260 \pm 0.0228$ & $0.2296 \pm 0.0070$ \\
        $\Shap_7$    & $0.0046$  & $0.1625 \pm 0.9376$  & $0.0336 \pm 0.0165$ & $0.0133 \pm 0.0044$ \\
        $\Shap_8$    & $0.2420$  & $0.4290 \pm 1.2446$  & $0.2296 \pm 0.0258$ & $0.2395 \pm 0.0072$ \\
        $\Shap_9$    & $0.0037$  & $0.1940 \pm 1.2565$  & $0.0337 \pm 0.0150$ & $0.0124 \pm 0.0037$ \\
        $\Shap_{10}$ & $0.0472$  & $0.1099 \pm 1.0295$  & $0.0530 \pm 0.0148$ & $0.0463 \pm 0.0064$ \\
        \bottomrule
    \end{tabular}
\end{table}

\begin{figure}[htbp]
    \centering
    \includegraphics[width=.8\linewidth]{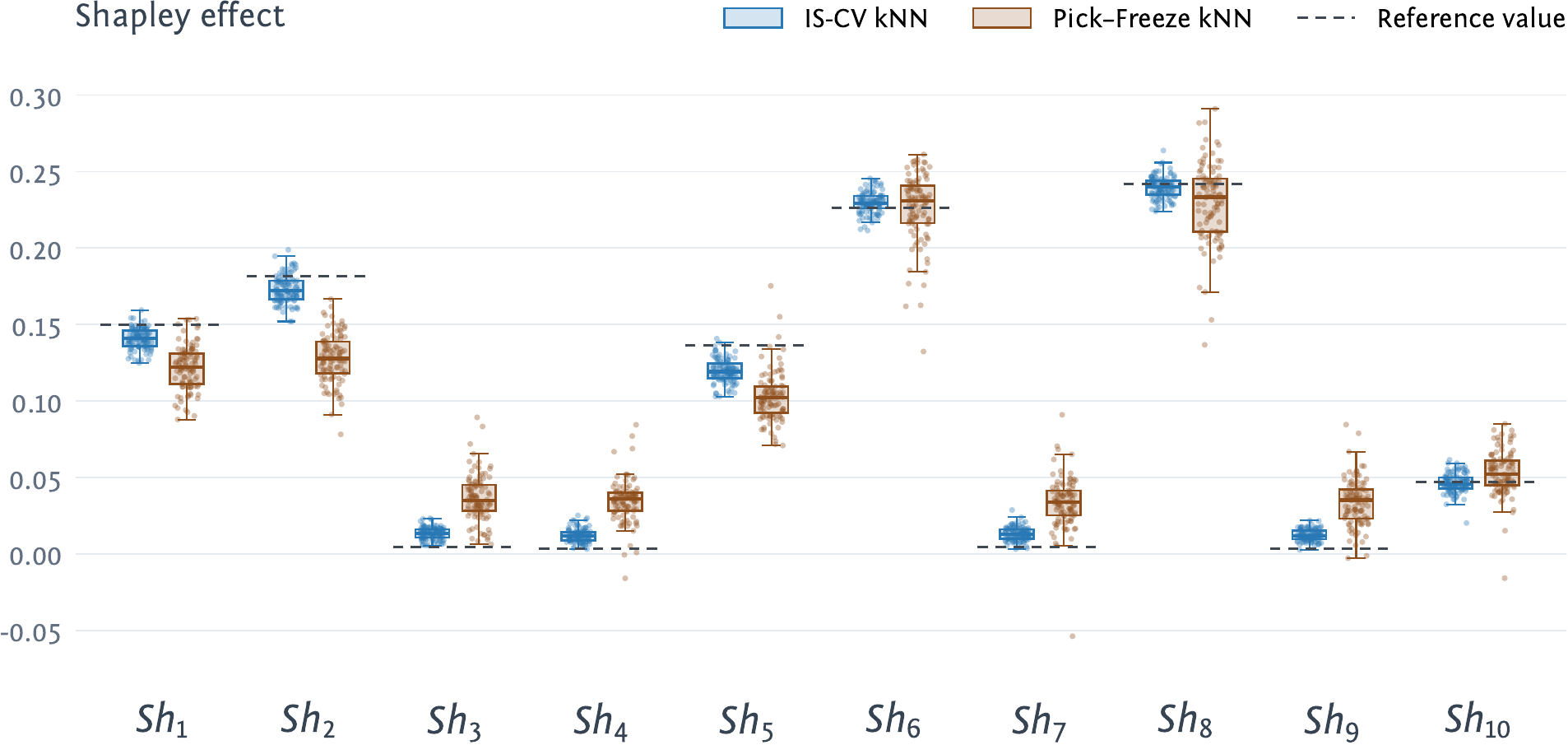}
    \caption{Shapley effects for the fire spread model with dependent inputs ($\rho_{m_d,U}=-0.8$).}
    \label{fig:fire_shap}
\end{figure}

For the Shapley effects, Figures~\ref{fig:fire_shap_indep} and~\ref{fig:fire_shap} and Tables~\ref{tab:fire_shapley_indep} and~\ref{tab:fire_shapley_dep} lead to similar conclusions with independent and dependent inputs. The classical Pick--Freeze estimator is unusable at this budget, since each of the $2^d-2$ conditional indices is estimated with only a few points. The Pick--Freeze kNN estimator, which uses the whole sample for every subset, has a much smaller variance, but it is clearly biased. It overestimates the negligible effects and, since the estimated Shapley effects sum to one, underestimates the most influential ones. The IS--CV kNN estimator reduces both the variance and this bias. Indeed, a better sampling distribution does not only reduce the variance, but also concentrates the points in the region of large outputs, where the nearest neighbours are then closer to each other. The nearest-neighbour approximation is thus more accurate where it matters most, which reduces the corresponding bias. A small positive bias remains on the negligible effects, which is likely due to the subsets of large cardinality. With dependent inputs, the correlation increases the Shapley effects of $m_d$ and $U$ and decreases that of $m_l$, and the proposed estimator keeps the same advantage. Overall, this semi-physical model highlights the practical impact of the proposed approach. Its heavy-tailed output, driven by rare input configurations, is precisely the setting in which sampling from $\fX$ is inefficient. In this setting, combining importance sampling and control variates substantially improves the estimation of the first-order Sobol indices and of the Shapley effects, with independent as well as dependent inputs, at the same computational budget.

\subsection{Additive quadratic function}

Second, we consider an additive quadratic model with exponentially decreasing coefficients. For $d$ independent standard Gaussian inputs, the model is defined by: \begin{equation} \phi(\xRandVec)=\sum_{i=1}^{d}a_iX_i^2,\qquad \mbox{where} \qquad a_i=\exp\left(-\frac{i-1}{10}\right) \quad \mbox{and} \quad \xRandVec \sim \mathcal{N}(\zeroVec,\iRandVec_d). \end{equation} We use $d = 10$ here. The decreasing coefficients induce a known ordering of input importance, while the quadratic dependence introduces nonlinearity without interactions. Consequently, the first-order and total-order Sobol indices coincide. Moreover, for an additive model with independent inputs, the Shapley effects equal the corresponding variance contributions, consistently with the framework of \cite{owen2014sobol}. Since $\V(X_i^2)=2$, all three sensitivity measures admit the analytical expression given for all $i\in\intlbracket 1,d\intrbracket$ by: \begin{equation}\Sob_i=\Sob_i^T=\Shap_i =\frac{a_i^2}{\sum_{j=1}^{d}a_j^2} =\frac{(1-e^{-1/5})e^{-(i-1)/5}}{1-e^{-d/5}}. \end{equation} The availability of exact sensitivity indices makes this example particularly useful for assessing estimator bias and variability without introducing uncertainty from numerically estimated reference values.

\begin{table}[htbp]
    \centering
    \caption{First-order Sobol indices for the additive quadratic model. Results are reported as empirical mean $\pm$ standard deviation over $100$ independent replications.}
    \label{tab:exp_sobol_first}
    \scriptsize
    \begin{tabular}{cccccc}
        \toprule
        Index       & Reference & Pick--Freeze        & Ranks               & Ranks IS--CV        & Ranks optimal IS    \\
        \midrule
        $\Sob_1$    & $0.2096$  & $0.2106 \pm 0.0307$ & $0.2094 \pm 0.0090$ & $0.2100 \pm 0.0068$ & $0.2149 \pm 0.0497$ \\
        $\Sob_2$    & $0.1716$  & $0.1723 \pm 0.0305$ & $0.1713 \pm 0.0079$ & $0.1705 \pm 0.0062$ & $0.1656 \pm 0.0556$ \\
        $\Sob_3$    & $0.1405$  & $0.1388 \pm 0.0226$ & $0.1420 \pm 0.0088$ & $0.1416 \pm 0.0068$ & $0.1411 \pm 0.0496$ \\
        $\Sob_4$    & $0.1151$  & $0.1141 \pm 0.0246$ & $0.1165 \pm 0.0074$ & $0.1150 \pm 0.0049$ & $0.1155 \pm 0.0474$ \\
        $\Sob_5$    & $0.0942$  & $0.0951 \pm 0.0262$ & $0.0934 \pm 0.0090$ & $0.0943 \pm 0.0056$ & $0.0911 \pm 0.0484$ \\
        $\Sob_6$    & $0.0771$  & $0.0761 \pm 0.0261$ & $0.0765 \pm 0.0082$ & $0.0770 \pm 0.0050$ & $0.0817 \pm 0.0487$ \\
        $\Sob_7$    & $0.0631$  & $0.0631 \pm 0.0236$ & $0.0628 \pm 0.0074$ & $0.0638 \pm 0.0057$ & $0.0616 \pm 0.0494$ \\
        $\Sob_8$    & $0.0517$  & $0.0512 \pm 0.0239$ & $0.0520 \pm 0.0068$ & $0.0515 \pm 0.0049$ & $0.0475 \pm 0.0566$ \\
        $\Sob_9$    & $0.0423$  & $0.0421 \pm 0.0242$ & $0.0427 \pm 0.0071$ & $0.0434 \pm 0.0054$ & $0.0414 \pm 0.0462$ \\
        $\Sob_{10}$ & $0.0347$  & $0.0351 \pm 0.0246$ & $0.0346 \pm 0.0078$ & $0.0339 \pm 0.0048$ & $0.0301 \pm 0.0469$ \\
        \bottomrule
    \end{tabular}
\end{table}

\begin{table}[htbp]
    \centering
    \renewcommand{\arraystretch}{1.2}
    \caption{Joint estimation of the first- and total-order Sobol indices for the additive quadratic model. Results are reported as empirical mean $\pm$ standard deviation over $100$ independent replications.}
    \label{tab:exp_sobol_joint}
    \scriptsize
    \setlength{\tabcolsep}{3pt}
    \begin{tabular}{cccc@{\hspace{1.5em}}cccc}
        \toprule
        \multicolumn{4}{c}{First-order indices} & \multicolumn{4}{c}{Total-order indices} \\
        \cmidrule(r){1-4}\cmidrule(l){5-8}
        Index       & Reference & Pick--Freeze        & IS--CV kNN          & Index         & Reference & Pick--Freeze        & IS--CV kNN          \\
        \midrule
        $\Sob_1$    & $0.2096$  & $0.2100 \pm 0.0328$ & $0.2100 \pm 0.0111$ & $\Sob_1^T$    & $0.2096$  & $0.2104 \pm 0.0221$ & $0.3389 \pm 0.0248$ \\
        $\Sob_2$    & $0.1716$  & $0.1674 \pm 0.0271$ & $0.1729 \pm 0.0076$ & $\Sob_2^T$    & $0.1716$  & $0.1725 \pm 0.0182$ & $0.2976 \pm 0.0257$ \\
        $\Sob_3$    & $0.1405$  & $0.1326 \pm 0.0274$ & $0.1403 \pm 0.0082$ & $\Sob_3^T$    & $0.1405$  & $0.1421 \pm 0.0167$ & $0.2651 \pm 0.0281$ \\
        $\Sob_4$    & $0.1151$  & $0.1151 \pm 0.0290$ & $0.1139 \pm 0.0089$ & $\Sob_4^T$    & $0.1151$  & $0.1146 \pm 0.0157$ & $0.2357 \pm 0.0290$ \\
        $\Sob_5$    & $0.0942$  & $0.0928 \pm 0.0233$ & $0.0959 \pm 0.0089$ & $\Sob_5^T$    & $0.0942$  & $0.0940 \pm 0.0119$ & $0.2100 \pm 0.0308$ \\
        $\Sob_6$    & $0.0771$  & $0.0730 \pm 0.0235$ & $0.0772 \pm 0.0093$ & $\Sob_6^T$    & $0.0771$  & $0.0768 \pm 0.0114$ & $0.1889 \pm 0.0319$ \\
        $\Sob_7$    & $0.0631$  & $0.0602 \pm 0.0226$ & $0.0649 \pm 0.0085$ & $\Sob_7^T$    & $0.0631$  & $0.0643 \pm 0.0097$ & $0.1722 \pm 0.0328$ \\
        $\Sob_8$    & $0.0517$  & $0.0471 \pm 0.0233$ & $0.0516 \pm 0.0068$ & $\Sob_8^T$    & $0.0517$  & $0.0535 \pm 0.0089$ & $0.1552 \pm 0.0353$ \\
        $\Sob_9$    & $0.0423$  & $0.0370 \pm 0.0236$ & $0.0427 \pm 0.0086$ & $\Sob_9^T$    & $0.0423$  & $0.0421 \pm 0.0075$ & $0.1428 \pm 0.0357$ \\
        $\Sob_{10}$ & $0.0347$  & $0.0305 \pm 0.0231$ & $0.0346 \pm 0.0072$ & $\Sob_{10}^T$ & $0.0347$  & $0.0352 \pm 0.0079$ & $0.1336 \pm 0.0365$ \\
        \bottomrule
    \end{tabular}
\end{table}

\begin{table}[htbp]
    \centering
    \caption{Shapley effects for the additive quadratic model. Results are reported as empirical mean $\pm$ standard deviation over $100$ independent replications.}
    \label{tab:exp_shapley}
    \small
    \begin{tabular}{ccccc}
        \toprule
        Index        & Reference & Pick--Freeze        & Pick--Freeze kNN    & IS--CV kNN          \\
        \midrule
        $\Shap_{1}$  & $0.2096$  & $0.2750 \pm 0.4849$ & $0.1743 \pm 0.0068$ & $0.2121 \pm 0.0063$ \\
        $\Shap_{2}$  & $0.1716$  & $0.1058 \pm 0.5023$ & $0.1486 \pm 0.0063$ & $0.1738 \pm 0.0056$ \\
        $\Shap_{3}$  & $0.1405$  & $0.1935 \pm 0.4699$ & $0.1267 \pm 0.0061$ & $0.1411 \pm 0.0046$ \\
        $\Shap_{4}$  & $0.1151$  & $0.0103 \pm 0.8132$ & $0.1087 \pm 0.0046$ & $0.1164 \pm 0.0044$ \\
        $\Shap_{5}$  & $0.0942$  & $0.1168 \pm 0.5223$ & $0.0945 \pm 0.0052$ & $0.0949 \pm 0.0045$ \\
        $\Shap_{6}$  & $0.0771$  & $0.0848 \pm 0.4437$ & $0.0838 \pm 0.0050$ & $0.0761 \pm 0.0032$ \\
        $\Shap_{7}$  & $0.0631$  & $0.0755 \pm 0.5776$ & $0.0747 \pm 0.0053$ & $0.0628 \pm 0.0034$ \\
        $\Shap_{8}$  & $0.0517$  & $0.0520 \pm 0.5373$ & $0.0676 \pm 0.0047$ & $0.0506 \pm 0.0036$ \\
        $\Shap_{9}$  & $0.0423$  & $0.0073 \pm 0.5136$ & $0.0627 \pm 0.0049$ & $0.0403 \pm 0.0036$ \\
        $\Shap_{10}$ & $0.0347$  & $0.0791 \pm 0.4370$ & $0.0584 \pm 0.0051$ & $0.0320 \pm 0.0033$ \\
        \bottomrule
    \end{tabular}
\end{table}

\begin{figure}[htbp]
    \centering
    \includegraphics[width=.9\linewidth]{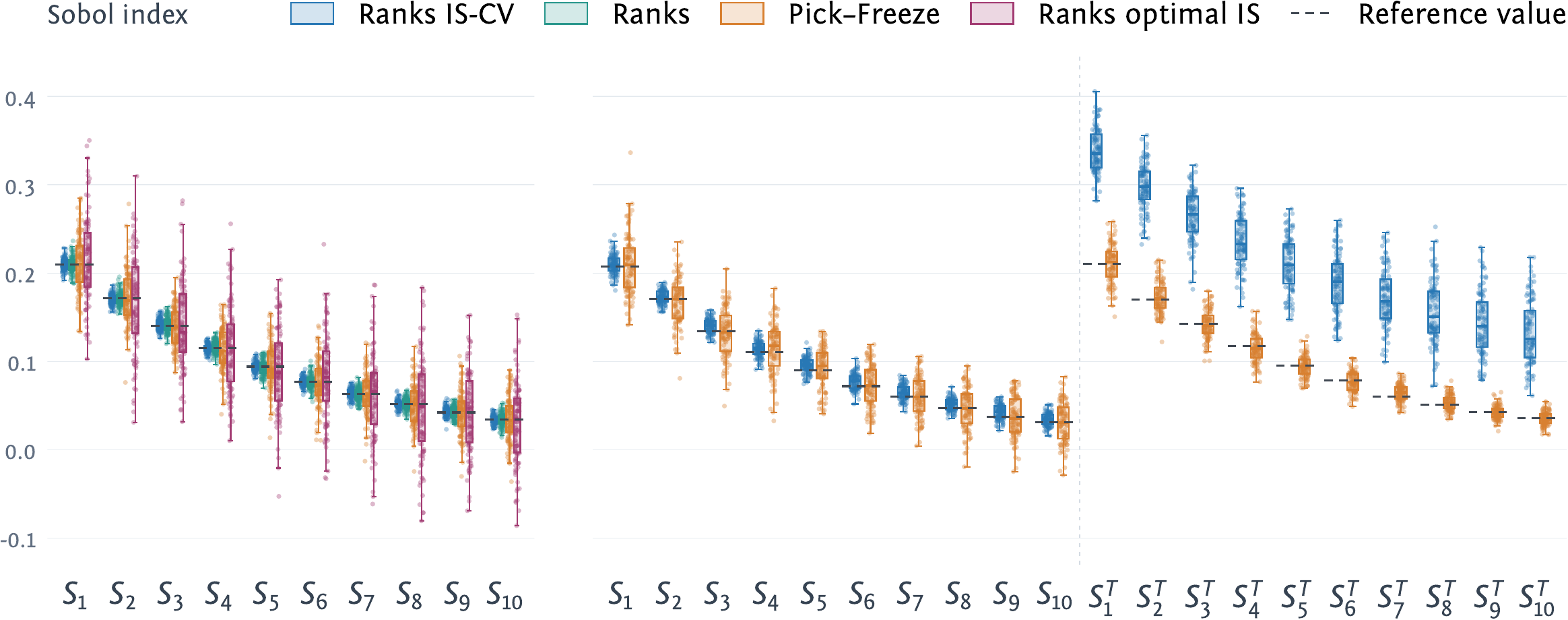}
    \caption{First-order Sobol indices estimated alone (left) and jointly with total-order indices (right) for the additive quadratic model.}
    \label{fig:exp_sobol}
\end{figure}

For the first-order Sobol indices, Figure~\ref{fig:exp_sobol} and Tables~\ref{tab:exp_sobol_first} and \ref{tab:exp_sobol_joint} show that the proposed IS--CV estimators reduce estimation variability compared with both standard rank and Pick--Freeze estimators, while remaining accurately centred on the analytical values. These improvements are observed whether first-order indices are estimated alone or together with total-order indices, illustrating the effectiveness of the proposed approach for first-order sensitivity analysis. The results are less favourable for total-order indices. The IS--CV estimator exhibits a substantial positive bias, unlike the nearly unbiased Pick--Freeze estimator. This behaviour is likely due to the nearest-neighbour approximation performed in the complementary input space, whose dimension is $d-1=9$. In this dimension, the nearest-neighbour approximation becomes inaccurate and degrades the estimator both in terms of bias and variance. This example therefore shows that the current implementation is reliable for first-order indices in dimension $10$, but that total-order estimation may be affected by the curse of dimensionality when the complementary subspace is too large.

\begin{figure}[htbp]
    \centering
    \includegraphics[width=.8\linewidth]{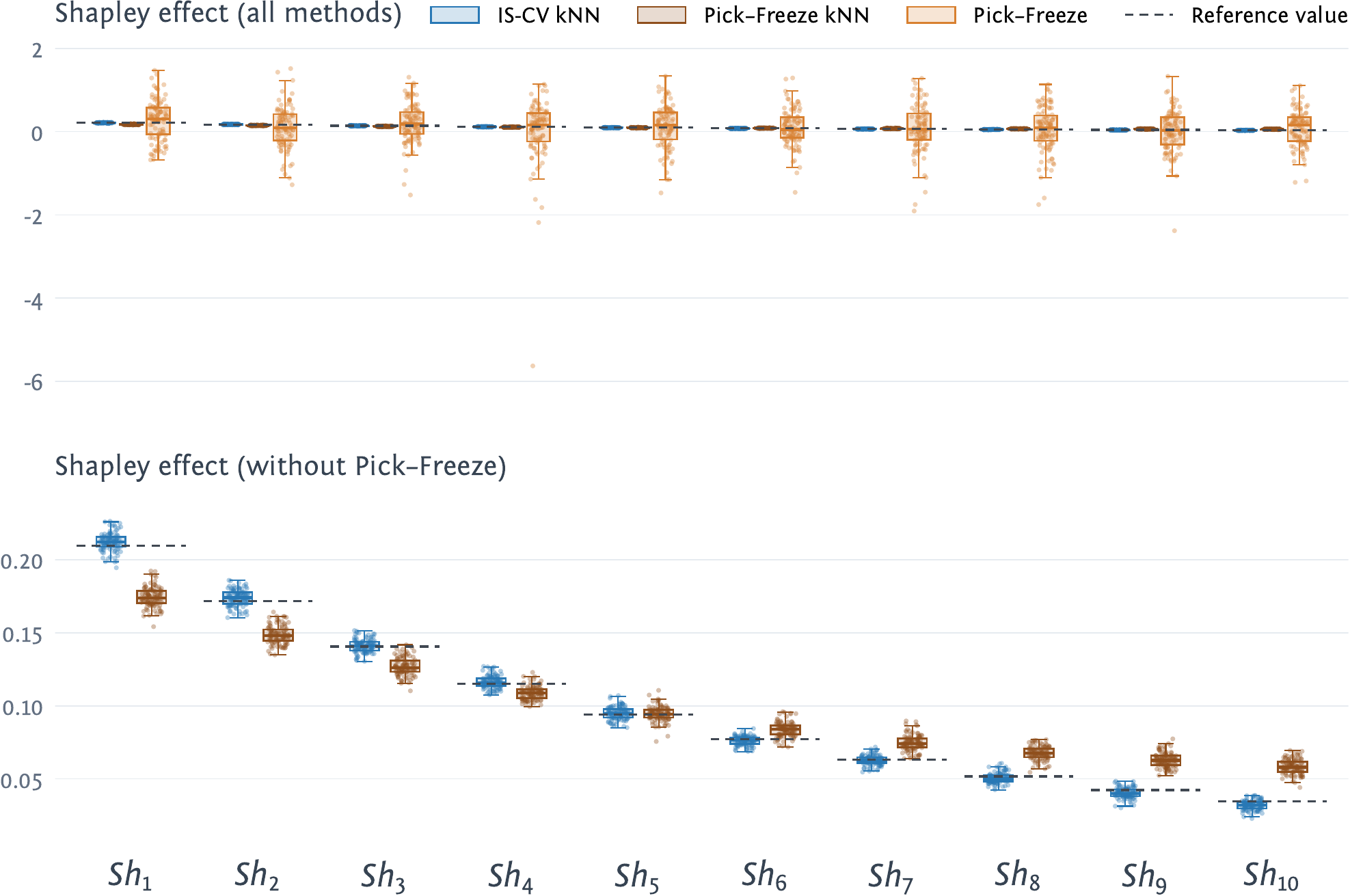}
    \caption{Shapley effects for the additive quadratic model: comparison including the Pick--Freeze estimator (above) and comparison restricted to the kNN estimators (below).}
    \label{fig:exp_shapley}
\end{figure}

For Shapley effects, Figure~\ref{fig:exp_shapley} and Table~\ref{tab:exp_shapley} show substantial improvements with the proposed IS--CV kNN estimator. Compared with both the classical Monte Carlo subset estimator and the standard Pick--Freeze kNN estimator, IS--CV considerably reduces estimation variability while also improving accuracy with respect to the analytical reference values. These results contrast with those obtained for the total-order indices, although the Shapley estimator also relies on nearest-neighbour approximations in subspaces of dimension up to $d-1$. A possible explanation is that each Shapley effect averages differences of closed indices over all subsets. For large subsets, both terms of each difference are affected by a similar bias, which is thus partly cancelled. In contrast, each total-order index depends directly on a closed index of dimension $d-1$. This partial cancellation is consistent with the small positive bias remaining on the negligible Shapley effects of the fire spread model. 

\subsection{Sobol $g$-function}

Finally, we consider a Gaussian-input variant of the Sobol $g$-function, a standard benchmark for global sensitivity analysis discussed by \cite{saltelli1995sensitivity}. The model is defined by: \begin{equation}
    \phi(\xRandVec) = \prod_{i=1}^{d}\frac{|4X_i-2|+a_i}{1+a_i}, \quad \mbox{where}\quad \xRandVec\sim\mathcal{N}(\zeroVec,\iRandVec_d),
\end{equation} where the non-negative parameters $a_i$ control the relative importance of the inputs, with larger values reducing their influence. We use $d=6$ and $(a_1,\dots,a_6)=(3,2,1,1,0.5,0.1)$. While the classical benchmark uses independent uniform inputs on $[0,1]$, we adopt standard Gaussian inputs because they are better suited to the Gaussian importance-sampling framework considered here. In particular, their unbounded support facilitates the construction of shifted and rescaled Gaussian proposal distributions without requiring truncation to the unit hypercube. Unlike the additive quadratic example, the multiplicative structure of the $g$-function generates interactions between inputs. This benchmark therefore provides a complementary setting for comparing the estimation of first-order and total-order Sobol indices and Shapley effects, which generally differ in the presence of interactions. Analytical reference values remain available through the moments of the independent factors, provided these moments are evaluated under the Gaussian input distribution.

\begin{table}[htbp]
    \centering
    \caption{First-order Sobol indices for the Gaussian-input Sobol $g$-function. Results are reported as empirical mean $\pm$ standard deviation over $100$ independent replications.}
    \label{tab:sobg_sobol_first}
    \small
    \begin{tabular}{cccccc}
        \toprule
        Index    & Reference & Pick--Freeze        & Ranks               & Ranks IS--CV        & Ranks optimal IS    \\
        \midrule
        $\Sob_1$ & $0.0357$  & $0.0404 \pm 0.0304$ & $0.0359 \pm 0.0095$ & $0.0359 \pm 0.0042$ & $0.0351 \pm 0.0170$ \\
        $\Sob_2$ & $0.0496$  & $0.0528 \pm 0.0290$ & $0.0487 \pm 0.0100$ & $0.0497 \pm 0.0041$ & $0.0494 \pm 0.0161$ \\
        $\Sob_3$ & $0.0736$  & $0.0798 \pm 0.0354$ & $0.0733 \pm 0.0110$ & $0.0740 \pm 0.0051$ & $0.0760 \pm 0.0178$ \\
        $\Sob_4$ & $0.0736$  & $0.0781 \pm 0.0316$ & $0.0737 \pm 0.0105$ & $0.0746 \pm 0.0049$ & $0.0724 \pm 0.0182$ \\
        $\Sob_5$ & $0.0927$  & $0.1000 \pm 0.0366$ & $0.0913 \pm 0.0093$ & $0.0920 \pm 0.0050$ & $0.0905 \pm 0.0181$ \\
        $\Sob_6$ & $0.1140$  & $0.1242 \pm 0.0424$ & $0.1140 \pm 0.0116$ & $0.1148 \pm 0.0043$ & $0.1102 \pm 0.0172$ \\
        \bottomrule
    \end{tabular}
\end{table}

\begin{table}[htbp]
    \centering
    \caption{Joint estimation of the first- and total-order Sobol indices for the Gaussian-input Sobol $g$-function. Results are reported as empirical mean $\pm$ standard deviation over $100$ independent replications.}
    \label{tab:sobg_sobol_joint}
    \small
    \setlength{\tabcolsep}{3pt}
    \begin{tabular}{cccc@{\hspace{1.5em}}cccc}
        \toprule
        \multicolumn{4}{c}{First-order indices} & \multicolumn{4}{c}{Total-order indices} \\
        \cmidrule(r){1-4}\cmidrule(l){5-8}
        Index    & Reference & Pick--Freeze        & IS--CV kNN          & Index      & Reference & Pick--Freeze        & IS--CV kNN          \\
        \midrule
        $\Sob_1$ & $0.0357$  & $0.0390 \pm 0.0273$ & $0.0349 \pm 0.0035$ & $\Sob_1^T$ & $0.1725$  & $0.1737 \pm 0.0879$ & $0.2598 \pm 0.0129$ \\
        $\Sob_2$ & $0.0496$  & $0.0515 \pm 0.0323$ & $0.0493 \pm 0.0040$ & $\Sob_2^T$ & $0.2273$  & $0.2075 \pm 0.0868$ & $0.3077 \pm 0.0119$ \\
        $\Sob_3$ & $0.0736$  & $0.0769 \pm 0.0353$ & $0.0736 \pm 0.0046$ & $\Sob_3^T$ & $0.3093$  & $0.2928 \pm 0.1030$ & $0.3788 \pm 0.0143$ \\
        $\Sob_4$ & $0.0736$  & $0.0741 \pm 0.0328$ & $0.0742 \pm 0.0047$ & $\Sob_4^T$ & $0.3093$  & $0.3159 \pm 0.0889$ & $0.3789 \pm 0.0129$ \\
        $\Sob_5$ & $0.0927$  & $0.0988 \pm 0.0361$ & $0.0925 \pm 0.0055$ & $\Sob_5^T$ & $0.3656$  & $0.3557 \pm 0.0869$ & $0.4291 \pm 0.0130$ \\
        $\Sob_6$ & $0.1140$  & $0.1198 \pm 0.0444$ & $0.1134 \pm 0.0048$ & $\Sob_6^T$ & $0.4203$  & $0.4199 \pm 0.0819$ & $0.4780 \pm 0.0142$ \\
        \bottomrule
    \end{tabular}
\end{table}

\begin{table}[htbp]
    \centering
    \caption{Shapley effects for the Gaussian-input Sobol $g$-function. Results are reported as empirical mean $\pm$ standard deviation over $100$ independent replications.}
    \label{tab:sobg_shapley}
    \small
    \begin{tabular}{ccccc}
        \toprule
        Index     & Reference & Pick--Freeze                  & Pick--Freeze kNN              & IS--CV kNN          \\
        \midrule
        $\Shap_1$ & $0.0905$  & $0.0513 \pm 0.2930$ & $0.1069 \pm 0.0119$ & $0.0956 \pm 0.0040$ \\
        $\Shap_2$ & $0.1215$  & $0.1404 \pm 0.2412$ & $0.1330 \pm 0.0117$ & $0.1240 \pm 0.0046$ \\
        $\Shap_3$ & $0.1703$  & $0.1833 \pm 0.2886$ & $0.1676 \pm 0.0128$ & $0.1693 \pm 0.0048$ \\
        $\Shap_4$ & $0.1703$  & $0.1977 \pm 0.2923$ & $0.1681 \pm 0.0114$ & $0.1709 \pm 0.0050$ \\
        $\Shap_5$ & $0.2057$  & $0.1717 \pm 0.3365$ & $0.1957 \pm 0.0135$ & $0.2034 \pm 0.0050$ \\
        $\Shap_6$ & $0.2418$  & $0.2556 \pm 0.2463$ & $0.2287 \pm 0.0122$ & $0.2369 \pm 0.0047$ \\
        \bottomrule
    \end{tabular}
\end{table}

\begin{figure}[htbp]
    \centering
    \includegraphics[width=.9\linewidth]{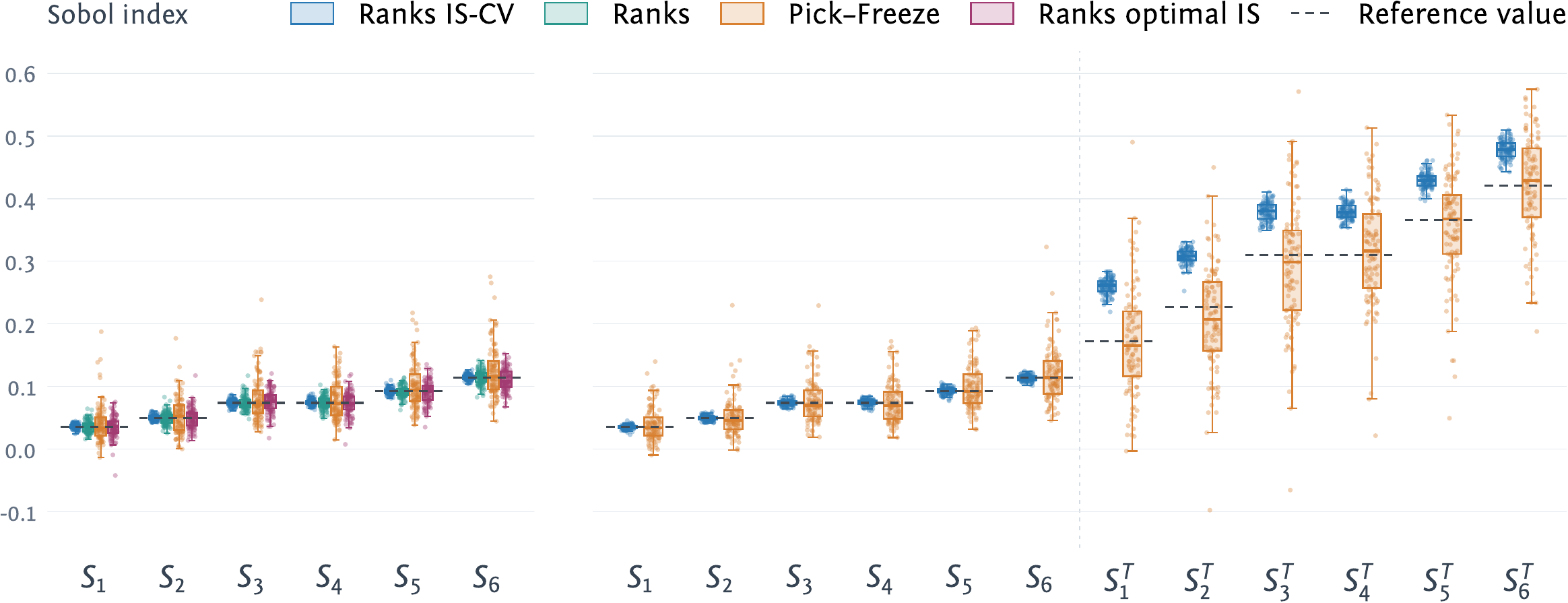}
    \caption{First-order Sobol indices estimated alone (left) and jointly with total-order indices (right) for the Gaussian-input Sobol $g$-function.}
    \label{fig:sobg}
\end{figure}

For the first-order Sobol indices, Figure~\ref{fig:sobg} and Tables~\ref{tab:sobg_sobol_first} and \ref{tab:sobg_sobol_joint} show that the proposed IS--CV estimators strongly reduce estimation variability compared with both the standard rank and Pick--Freeze estimators, while remaining accurately centred on the analytical values. The gain over Pick--Freeze is particularly large, and the improvement over the rank estimator is also clear. These conclusions hold whether the first-order indices are estimated alone or jointly with the total-order indices. For the total-order indices, the interactions make the problem more demanding. As shown in Table~\ref{tab:sobg_sobol_joint} and the right panel of Figure~\ref{fig:sobg}, IS--CV considerably reduces the dispersion compared with Pick--Freeze. However, it also exhibits a systematic positive bias, whereas the Pick--Freeze estimator is nearly unbiased. This indicates that the variance reduction remains effective, but that the nearest-neighbour approximation used in the complementary space introduces a non-negligible bias. At the considered budget, the variance reduction only partly compensates for this bias, and the improvement is much less clear-cut than for first-order indices.

\begin{figure}[htbp]
    \centering
    \includegraphics[width=.8\linewidth]{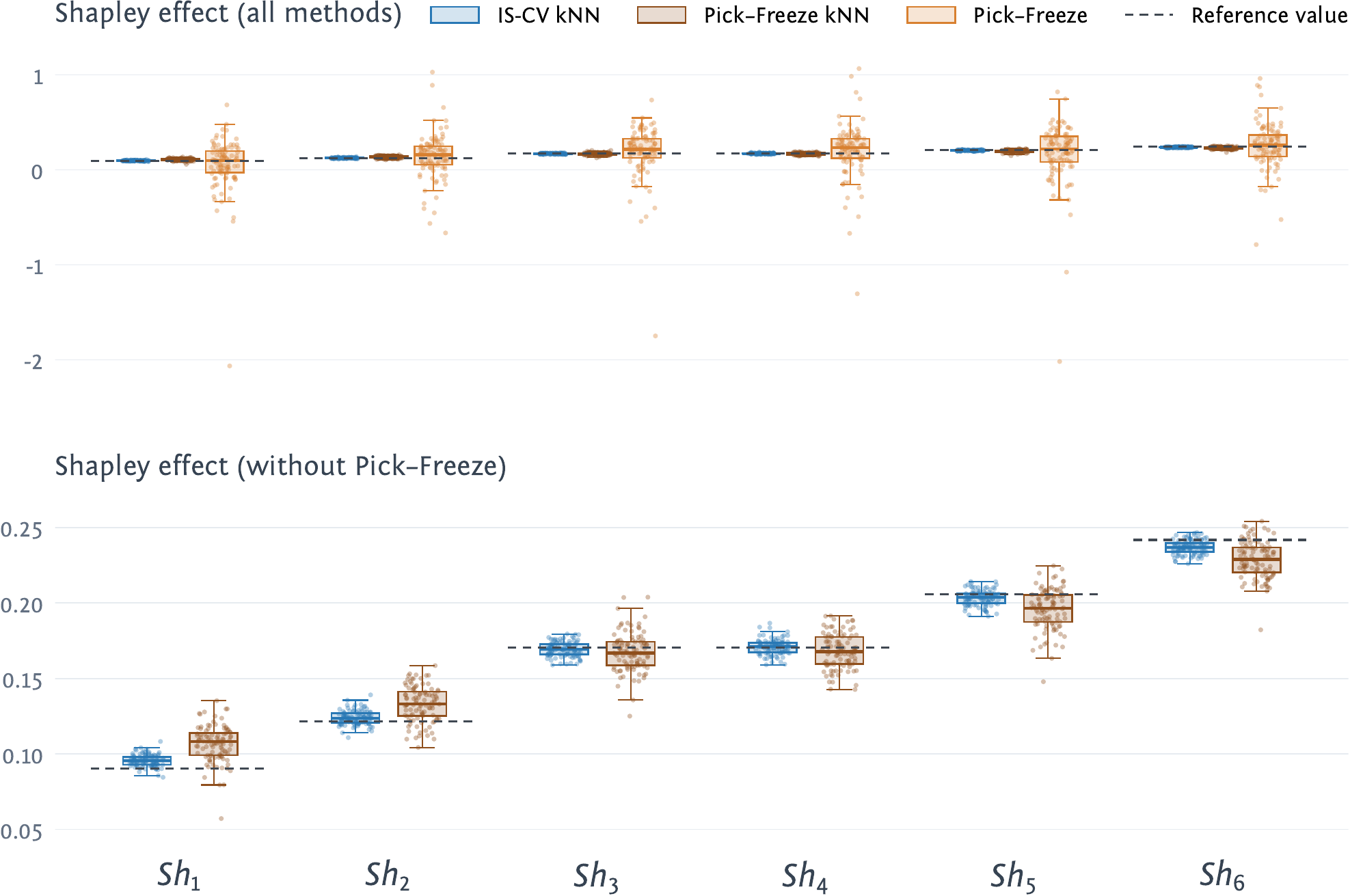}
    \caption{Shapley effects for the Gaussian-input Sobol $g$-function: comparison including the Pick--Freeze estimator (above) and comparison restricted to the kNN estimators (below).}
    \label{fig:sobg_shap}
\end{figure}

The Shapley effects in Figure~\ref{fig:sobg_shap} and Table~\ref{tab:sobg_shapley} provide the clearest benefit of the proposed method on this test case. The classical subset estimator is essentially unusable at this budget because of its very large dispersion. Compared with the Pick--Freeze kNN estimator, IS--CV kNN reduces both the variance and the bias. These results confirm that the IS--CV correction is particularly effective for Shapley effects, where it improves both the stability and the centring of the estimates, even in the presence of interactions.

\FloatBarrier

\section{Conclusion and perspectives}
\label{sec:conclusion}

In the present article, we are interested in the efficient estimation of variance-based sensitivity indices under a fixed computational budget. More precisely, we focus on Sobol indices and Shapley effects, which can be written as functions of several conditional expectations. This multiple-expectation structure motivates the search for an optimal common sampling strategy and for estimators that make the best possible use of the resulting sample. The objective is therefore not only to estimate all indices simultaneously, but also to design sampling distributions and IS--CV estimators that jointly reduce the variances of the estimated quantities. To this end, we introduce new estimators combining both importance sampling and control variates in the common-sample setting, both for rank-based estimators of first-order Sobol indices and for nearest-neighbour estimators of Shapley effects. To do so, we first show that for any conditional index $\eta_u$, a suitable choice of control function and control parameter can theoretically lead to a zero-variance estimator. However, these optimal estimators cannot be used in practice since they require the knowledge of the very quantities being estimated. Motivated by this result, we propose an IS--CV strategy based on approximating the optimal control functions and on using a single auxiliary sampling distribution to estimate all indices simultaneously. This approach preserves the computational advantage of rank-based and nearest-neighbour procedures while exploiting variance reduction through importance sampling and control variates. More precisely, the proposed methodology is organised in two successive stages as described in \Algref{algo:iscv}. First, an exploratory sample drawn from the original input distribution is used to construct approximations of the optimal control functions and to build the unique auxiliary sampling distribution. Second, conditionally on the initial sample, the final observations
are drawn independently from the fitted auxiliary density and used
to compute the IS--CV estimates. The fitted densities are therefore
held fixed during the final estimation stage. This separation between the learning stage and the estimation stage is important: it avoids reusing the same observations to fit the control functions and to estimate the indices, and therefore preserves the statistical properties of the IS--CV estimators. Finally, a simple post-processing step yields estimates of the sensitivity indices of interest.

The numerical experiments show that the proposed IS--CV estimators strongly reduce the variance of first-order Sobol indices compared with Pick--Freeze and standard rank estimators, while keeping a negligible bias. For Shapley effects, IS--CV kNN provides the clearest improvement, reducing both bias and variance compared with both Pick--Freeze and Pick--Freeze kNN estimators. For total-order Sobol indices, the proposed method is not competitive in its current form because of the bias of the nearest-neighbour approximation in the complementary subspace, which is largely averaged out in the Shapley effects but not in the total-order indices. Overall, the method is effective for first-order Sobol indices and Shapley effects under a fixed computational budget, while total-order estimation requires further improvement in higher dimension.

Several perspectives can be considered. A first direction concerns the scalability of the proposed approach with respect to the input dimension. In particular, the bias observed for total-order Sobol indices suggests that the nearest-neighbour approximation should be replaced or combined with more robust non-parametric procedures, such as kernel-based estimators \cite{da2026sensitivity} or random-forest-based approaches like SHAFF \cite{benard2022shaff}, while preserving the variance-reduction benefits of IS--CV. A second direction concerns the approximation of the theoretically optimal estimators and the statistical properties of the proposed algorithm. Indeed, the procedure developed in this work can be viewed as one possible way of approximating these optimal estimators, but alternative strategies could be investigated and potentially lead to further efficiency gains. Moreover, a deeper theoretical analysis of the algorithm, including the impact of approximating the optimal importance-sampling distribution and estimating the control variates on the bias, consistency, and asymptotic variance of the resulting estimators, would help clarify the conditions under which the theoretical efficiency gains are preserved in practice. A third perspective is related to the ratio structure of sensitivity indices: since Sobol and Shapley indices involve ratios of estimated quantities, recent control-variate strategies specifically designed for ratios of expectations~\cite{bocquet2025control} could further improve the stability of the final estimators. Finally, the same ideas could be extended to reliability-oriented sensitivity analysis (ROSA), where the quantities of interest are often rare-event probabilities or functions of them. In that context, an adaptive procedure for updating both the importance-sampling distribution and the control variates would be particularly useful to target the most informative regions of the input space and to estimate jointly both the failure probability and reliability-oriented sensitivity indices.

\section*{Data availability statement}
No external dataset was used in this study: all data were generated by simulation from the models described in Section~\ref{sec:numerical_experiments}. The code used to produce all numerical results is publicly available at \url{https://github.com/Julien6431/SobolRanks_ISCV}.

\section*{Conflict of interest}
All authors certify that they have no affiliations with or involvement in any organization or entity with any financial interest or non-financial interest in the subject matter or materials discussed in this manuscript.

\section*{Declaration of generative AI use}
During the preparation of this work the authors used Claude (Anthropic) to improve the readability and language of the manuscript, and to check its consistency. After using this tool, the authors reviewed and edited the content as needed and take full responsibility for the content of the publication.

\section*{Appendix}

\begin{appendices}

\section{Proof of \Propref{prop:eta_iscv}}
\label{app:eta_iscv}
\begin{proof}
Under $g$, $\xRandVec$ and $\xRandVec^u$ are conditionally independent given $\xRandVec_u$ and have the same conditional distribution. By the definitions of the weights, we have:
\begin{equation*}
\E_g\left[W_u(\xRandVec)\mid\xRandVec_u\right]
=\sqrt{\dfrac{\fX_u(\xRandVec_u)}{g_u(\xRandVec_u)}}\E\left[\phi(\xRandVec)\mid\xRandVec_u\right],
\qquad
\E_g\left[H_u(\xRandVec;h)\mid\xRandVec_u\right]
=\sqrt{\dfrac{h_u(\xRandVec_u)}{g_u(\xRandVec_u)}}.
\end{equation*}
Consequently, under the support assumptions:
\begin{align*}
&\E_g\left[\E_g\left(W_u(\xRandVec)\mid\xRandVec_u\right)^2\right]
=\E_g\left[\dfrac{\fX_u(\xRandVec_u)}{g_u(\xRandVec_u)}
\E\left(\phi(\xRandVec)\mid\xRandVec_u\right)^2\right]
=\E\left[\E\left(\phi(\xRandVec)\mid\xRandVec_u\right)^2\right]
=\eta_u,\\
&\E_g\left[\E_g\left(H_u(\xRandVec;h)\mid\xRandVec_u\right)^2\right]
=\E_g\left[\dfrac{h_u(\xRandVec_u)}{g_u(\xRandVec_u)}\right]
=\int_{\mathbb{X}_u}h_u(\xVec_u)\,d\xVec_u
=1.
\end{align*}
Since $\phi$ is square integrable and $h$ is a density function, all expectations below are finite. It follows that for every $\beta\in\R$:
\begin{align*}
\eta_u
&=\E_g\left[\E_g\left(W_u(\xRandVec)\mid\xRandVec_u\right)^2-\beta\E_g\left(H_u(\xRandVec;h)\mid\xRandVec_u\right)^2\right]+\beta\\
&=\E_g\left[W_u(\xRandVec)\E_g\left(W_u(\xRandVec)\mid\xRandVec_u\right)-\beta H_u(\xRandVec;h)\E_g\left(H_u(\xRandVec;h)\mid\xRandVec_u\right)\right]+\beta\\
&=\E_g\left[W_u(\xRandVec)W_u(\xRandVec^u)-\beta H_u(\xRandVec;h)H_u(\xRandVec^u;h)\right]+\beta.
\end{align*}
The second equality follows by conditioning each product on $\xRandVec_u$ and applying the law of total expectation. The last equality follows from the conditional independence and identical conditional distributions of $\xRandVec$ and $\xRandVec^u$ given $\xRandVec_u$.
\end{proof}

\section{Proofs for \Secref{ssec:optimal_iscv}}

\subsection{Proof of Lemma~\ref{lem:conditional_optimal_control}}
\label{app:optimal_iscv}

\begin{proof}
Fix an admissible sampling density $g$. By the Hilbert-space characterisation of control variates~\cite{glynn2002some}, an optimal control among square-integrable functions of $\xRandVec$ is the orthogonal projection of $W_u(\xRandVec)W_u(\xRandVec^u)$ onto this space, namely its conditional expectation given $\xRandVec$. Conditional independence and the definitions of the weights give:
\[
c_u^\star(\xRandVec)=\E_g\left[W_u(\xRandVec)W_u(\xRandVec^u)\mid\xRandVec\right]=W_u(\xRandVec)\E_g\left[W_u(\xRandVec^u)\mid\xRandVec_u\right]=\frac{\phi(\xRandVec)\fX(\xRandVec)\E[\phi(\xRandVec)\mid\xRandVec_u]}{g(\xRandVec)}.
\]
Moreover, by orthogonality, for every admissible density $h$ with $h/g\in L^2(g)$ and every $\beta\in\R$:
\[
\V_g\left[W_u(\xRandVec)W_u(\xRandVec^u)-\beta\left(\frac{h(\xRandVec)}{g(\xRandVec)}-1\right)\right]=\V_g\left[W_u(\xRandVec)W_u(\xRandVec^u)-c_u^\star(\xRandVec)\right]+\V_g\left[c_u^\star(\xRandVec)-\beta\frac{h(\xRandVec)}{g(\xRandVec)}\right],
\]
which proves the variance inequality.

We now seek a density $h$ for which the conditional expectation of the product control given $\xRandVec$ is proportional to this optimal projection, since a non-zero rescaling can be absorbed into the control coefficient. By conditional independence:
\[
\E_g\left[H_u(\xRandVec;h)H_u(\xRandVec^u;h)\mid\xRandVec\right]=H_u(\xRandVec;h)\sqrt{\frac{h_u(\xRandVec_u)}{g_u(\xRandVec_u)}}=\frac{h(\xRandVec)}{g(\xRandVec)}.
\]
Since $h$ is a density, this conditional expectation has mean one. Under the non-negativity assumption, $c_u^\star\geq0$ and $\E_g[c_u^\star(\xRandVec)]=\eta_u>0$, so its unique proportional normalisation with expectation one is $c_u^\star/\eta_u$. Matching these quantities therefore gives:
\[
h(\xVec)=\frac{g(\xVec)c_u^\star(\xVec)}{\eta_u}=\frac{\phi(\xVec)\fX(\xVec)\E[\phi(\xRandVec)\mid\xRandVec_u=\xVec_u]}{\eta_u}=\goptu(\xVec).
\]
This function is non-negative and integrates to one, while $h/g=c_u^\star/\eta_u\in L^2(g)$ by conditional Jensen's inequality. The matching condition determines $h$ uniquely, up to null sets, on the support of $g$.
\end{proof}

\subsection{Proof of \Thmref{thm:optimal_iscv}}
\label{app:optimal_iscv2}

\begin{proof}
First, note that $\goptu$ is an admissible control density since it is a probability density whose support is contained in that of $\phi\fX$.

(i) By definition of $\goptu$, its marginal density is:
\[
(\goptu)_u(\xVec_u)=\frac{\fX_u(\xVec_u)}{\eta_u}\E_{\fX}\left[\phi(\xRandVec)\mid\xRandVec_u=\xVec_u\right]^2.
\]
Since $\phi$ is non-negative, the definitions of the weights therefore give:
\[
H_u(\xVec;\goptu)=\frac{\goptu(\xVec)}{g(\xVec)}\sqrt{\frac{g_u(\xVec_u)}{(\goptu)_u(\xVec_u)}}=\frac{\phi(\xVec)\fX(\xVec)}{\sqrt{\eta_u}\,g(\xVec)}\sqrt{\frac{g_u(\xVec_u)}{\fX_u(\xVec_u)}}=\frac{W_u(\xVec)}{\sqrt{\eta_u}}.
\]
These equalities initially hold where the denominators are positive. When the conditional expectation vanishes, non-negativity implies that $\phi\fX=0$ almost everywhere on the corresponding fibre, and both weights are taken to be zero. Thus the identity holds $g$-almost surely. Choosing versions of both weights equal to zero on the exceptional null sets and outside the support of $g$ makes the identity pointwise. Multiplying it at $\xVec$ and $\xVec'$ proves \eqref{eq:pointwise_cancel}.

(ii) For a pair $(\xRandVec,\xRandVec^u)$ under $g$, point~(i) gives:
\[
W_u(\xRandVec)W_u(\xRandVec^u)-\eta_u\left[H_u(\xRandVec;\goptu)H_u(\xRandVec^u;\goptu)-1\right]=\eta_u\qquad\text{a.s.}
\]
Hence $\beta_u^\star=\eta_u$ yields a constant estimator and attains the smallest possible variance, namely zero. This conclusion also covers the degenerate case where the product control is constant, in which case every coefficient is optimal.

Finally, conditioning \eqref{eq:pointwise_cancel} for $(\xRandVec,\xRandVec^u)$ on $\xRandVec$ and using conditional independence under $g$ yields:
\[
W_u(\xRandVec)\E_g\left[W_u(\xRandVec)\mid\xRandVec_u\right]-\beta_u^\star H_u(\xRandVec;\goptu)\E_g\left[H_u(\xRandVec;\goptu)\mid\xRandVec_u\right]=0\qquad\text{a.s.}
\]
The variance stated in the theorem is therefore zero.
\end{proof}
\subsection{Proof of Corollary~\ref{cor:iscv_zero_variance}}
\label{app:iscv_zero_variance}

\begin{proof}
The pointwise identity in Theorem~\ref{thm:optimal_iscv}(i) applies directly to the pairs selected by the rank-based and nearest-neighbour procedures. With the prescribed oracle controls and coefficients, every summand in \eqref{eq:eta_iscv_est} and \eqref{eq:eta_iscv_est_knn} vanishes. Therefore:
\[
\etaiISCV=\eta_i,\qquad
\etauISCVkNN=\eta_u
\qquad\text{a.s.},
\]
simultaneously for all indices considered, which proves the first assertion.

Under the additional assumptions, the oracle moment estimators satisfy $\widehat{\eta}_{\mathrm{ISCV}}=\eta$ and $\widehat{\eta}^{(2)}_{\mathrm{ISCV}}=\eta^{(2)}$ almost surely. Since $\eta^{(2)}-\eta^2=\V(Y)>0$, the closed Sobol estimators equal their targets $\VEu/\V(Y)$ almost surely. This gives exact first-order indices as special cases, exact total-order indices by taking complements of the corresponding closed indices, and exact Shapley effects through the full subset aggregation in \eqref{eq:shapley}. All these estimators therefore have zero variance.
\end{proof}

\section{Proof of \Propref{prop:variance_gmu_pf}}
\label{app:variance_gmu_pf}
\begin{proof}
For any $u\in\dMultiSetBar$, let $m_u(\xVec_u)=\E_{\fX}[\phi(\xRandVec)\mid \xRandVec_u=\xVec_u]$ for all $\xVec_u\in\mathbb{X}_{u}$. Then, the marginal PDF of $\gopt$ with respect to $u$ is given for all $\xVec_u\in\mathbb{X}_{u}$ by: \begin{align*}
\gopt_u(\xVec_u)
&=\int_{\mathbb{X}_{-u}} \gopt\left(\xVec_u,\xVec_{-u}\right)\,d\xVec_{-u}\\
&=\frac{1}{\eta}\int_{\mathbb{X}_{-u}} \phi\left(\xVec_u,\xVec_{-u}\right)\fX(\xVec_u,\xVec_{-u})\,d\xVec_{-u}
&&\text{(definition of $\gopt$)}\\
&=\frac{\fX_u(\xVec_u)}{\eta}\int_{\mathbb{X}_{-u}} \phi\left(\xVec_u,\xVec_{-u}\right)f_{\xRandVec_{-u}\mid \xRandVec_u=\xVec_u}(\xVec_{-u})\,d\xVec_{-u}
&&\text{(factorisation of $\fX$)}\\
&=\frac{\fX_u(\xVec_u)}{\eta}\E_{\fX}\left(\phi\left(\xRandVec\right)\mid \xRandVec_u=\xVec_u\right)
&&\text{(definition of conditional expectation)}\\
&=\frac{\fX_u(\xVec_u)m_u(\xVec_u)}{\eta}.
\end{align*}
Hence:
$$W_u(\xVec)=\phi(\xVec)\frac{\fX(\xVec)}{\gopt(\xVec)}\sqrt{\frac{\gopt_u(\xVec_u)}{\fX_u(\xVec_u)}}=\sqrt{\eta \, m_u(\xVec_u)}.$$
Thus, since $\xRandVec$ and $\xRandVec^u$ have the same distribution conditionally on $\xRandVec_u$, we have $W_u(\xRandVec)W_u(\xRandVec^u)=\eta m_u(\xRandVec_u)$. As a consequence, we have: 
\begin{align*}
    \V_\gopt&\left(W_u(\xRandVec)W_u(\xRandVec^u)\right) =\V_\gopt\left(\eta\,m_u(\xRandVec_u)\right)\\
    &=\eta^2\V_\gopt\left(m_u(\xRandVec_u)\right)\\
    &=\eta^2\left[\E_\gopt\left(m_u(\xRandVec_u)^2\right) - \E_\gopt\left(m_u(\xRandVec_u)\right)^2\right]\\
    &=\eta^2\left[\E_\fX\left(m_u(\xRandVec_u)^2\dfrac{\fX_u\left(\xRandVec_u\right) m_u\left(\xRandVec_u\right)}{\eta\,\fX_u\left(\xRandVec_u\right)}\right) - \E_\fX\left(m_u(\xRandVec_u)\dfrac{\fX_u\left(\xRandVec_u\right) m_u\left(\xRandVec_u\right)}{\eta\,\fX_u\left(\xRandVec_u\right)}\right)^2\right]&&\text{(IS trick)}\\
    &=\eta^2\left[\dfrac{1}{\eta}\E_\fX\left(m_u(\xRandVec_u)^3\right) - \dfrac{1}{\eta^2}\E_\fX\left(m_u(\xRandVec_u)^2\right)^2\right]\\
    &=\eta\,\E_{\fX}\!\left[m_u(\xRandVec_u)^3\right]-\eta_u^2.
\end{align*}
In addition, we have:$$
\V_{\fX}\!\left(\phi(\xRandVec)\phi(\xRandVec^u)\right)=\E_{\fX}\!\left[\phi(\xRandVec)^2\phi(\xRandVec^u)^2\right]-\eta_u^2.$$
By independence of $\xRandVec$ and $\xRandVec^u$ conditionally on $\xRandVec_u$, we have $\E_{\fX}\!\left[\phi(\xRandVec)^2\phi(\xRandVec^u)^2\right]
=\E_{\fX}\!\left[\E_{\fX}\!\left[\phi(\xRandVec)^2\mid \xRandVec_u\right]^2\right]$. Then, by applying Jensen's inequality to the convex function $x\mapsto x^2$, we have: $$\E_\fX\left(\phi\left(\xRandVec\right)^2\mid\xRandVec_u\right) \geq \E_\fX\left(\phi\left(\xRandVec\right)\mid\xRandVec_u\right)^2,$$ and so:$$\E_{\fX}\!\left[\phi(\xRandVec)^2\phi(\xRandVec^u)^2\right]
=\E_{\fX}\!\left[\E_{\fX}\!\left[\phi(\xRandVec)^2\mid \xRandVec_u\right]^2\right]\geq \E_{\fX}\!\left[m_u(\xRandVec_u)^4\right]
\geq \eta\,\E_{\fX}\!\left[m_u(\xRandVec_u)^3\right],$$
where the last inequality follows from $\eta=\E_{\fX}[m_u(\xRandVec_u)]$ and the monotonicity of $x\mapsto x^3$ ($\Covar(Z,Z^3)\geq 0$ for any real-valued random variable $Z$). Finally: $$\V_{\fX}\!\left(\phi(\xRandVec)\phi(\xRandVec^u)\right)=\E_{\fX}\!\left[\phi(\xRandVec)^2\phi(\xRandVec^u)^2\right]-\eta_u^2\geq\V_{\gopt}\!\left(W_u(\xRandVec)W_u(\xRandVec^u)\right).$$

\end{proof}

\clearpage
\section{Equations of the fire spread model in Section \ref{ssec:fire_spread}}
\label{app:fire_spread_eqs}

Given the random input vector $\xRandVec = \left(\delta,\sigma,h,\rho_p,m_l,m_d,S_T,U,\mathrm{tan} \ \varphi,P\right)$, the rate of spread $R$ is obtained through the following system of equations:

$$\begin{array}{llr}
    &R =\dfrac{I_R\xi\left(1+\phi_W+\phi_S\right)}{\rho_b\epsilon Q_{ig}}&\text{rate of fire-spread, ft.min}^{-1}\\
    &  \hspace{-.5cm}\text{where} \notag \\
    &w_0 = \dfrac{4.8}{4.8824} \times \dfrac{1}{1+\exp\left[(15-\delta)/3.5\right]}&\text{fuel loading, kg.m}^{-2} \\
    &\Gamma_{\text{max}} = \dfrac{\sigma^{1.5}}{495+0.0594\sigma^{1.5}}&\text{maximum reaction velocity, min}^{-1}\\
    &\beta_{\text{op}} = 3.348\sigma^{-0.8189}&\text{optimum packing ratio}\\
    &A = 133\sigma^{-0.7913}\\
    &\theta^* = \dfrac{301.4 - 305.87(m_l-m_d)+2260m_d}{2260m_l}\\
    &\theta = \mathrm{min}\left(1,\mathrm{max}\left(0,\theta^*\right)\right)\\
    &\mu_M = \exp\left[-7.3Pm_d - (7.3\theta+2.13)(1-P)m_l\right]&\text{moisture damping coefficient}\\
    &\mu_S = 0.174S_T^{-0.19}&\text{mineral damping coefficient}\\
    &C = 7.47\exp\left[-0.133\sigma^{0.55}\right]\\
    &B = 0.02526\sigma^{0.54}\\
    &E = 0.715\exp\left[-3.59\times10^{-4}\sigma\right]\\
    &w_n = w_0(1-S_T)&\text{net fuel loading, lb.ft}^{-2}\\
    &\rho_b = \dfrac{w_0}{\delta}&\text{ovendry bulk density, lb.ft}^{-3}\\
    &\epsilon = \exp\left[\dfrac{-138}{\sigma}\right]&\text{effective heating number}\\
    &Q_{ig} = 130.87 + 1054.43m_d&\text{heat of preignition, Btu.lb}^{-1}\\
    &\beta = \dfrac{\rho_b}{\rho_p}&\text{packing ratio}\\
    &\Gamma = \Gamma_{\text{max}}\left(\dfrac{\beta}{\beta_{\text{op}}}\right)^A\exp\left[A\left(1-\dfrac{\beta}{\beta_{\text{op}}}\right)\right]&\text{optimum reaction velocity, min}^{-1}\\
    &\xi = \dfrac{\exp\left[\left(0.792+0.681\sigma^{0.5}\right)\left(\beta+0.1\right)\right]}{192+0.2595\sigma}&\text{propagating flux ratio}\\
    &\phi_W = CU^B\left(\dfrac{\beta}{\beta_{\text{op}}}\right)^{-E}&\text{wind coefficient}\\
    &\phi_S = 5.275\beta^{-0.3}\left(\mathrm{tan} \ \varphi\right)^2&\text{slope factor}\\
    &I_R = \Gamma w_n h \mu_M \mu_S&\text{reaction intensity, Btu.ft}^{-2}\text{.min}^{-1}.
\end{array}$$ Note that the expression of the fuel loading $w_0$ according to the fuel depth $\delta$ is conjectured from the data analysis performed in \cite{salvador2001global}. In addition, it is important to remark that almost all the above equations, which mainly come from \cite{rothermel1972mathematical}, are given in imperial units whereas the inputs are specified in metric units in Table \ref{table:distr_fire_spread}. In order to have consistent results, it is thus necessary to convert the input variables into the imperial units at the beginning of the numerical computations and to convert the output into $\mathrm{cm.s}^{-1}$ at the end.

\end{appendices}

\bibliography{mybibfile}

\end{document}